# Optoelectronic and photovoltaic properties of lead-free $Ca_3BiBr_3$ halide perovskite under strain: a DFT and SCAPS-1D study

Parmith Utsho[a,*], Manik Ibrahim[b], Purbita Mahalder[c]

[a] *Department of Electrical and Electronic Engineering, Khulna University of Engineering and Technology (KUET), Khulna 9203, Bangladesh*

[b] *School of Mechanical, Aerospace, and Materials Engineering, Southern Illinois University Carbondale, Carbondale, IL 62901, USA*

[c] *Department of Process, Energy and Environmental Systems Engineering, Technische Universität Berlin, Straße des 17. Juni 135, 10623 Berlin, Germany*

*Corresponding author.

*E-mail addresses:* parmith123@gmail.com (P. Utsho), manikibrahim2001@gmail.com (M. Ibrahim), purbitamahalder1201@gmail.com (P. Mahalder)

## Abstract

Lead-free inorganic halide perovskites are attracting growing interest as solar absorbers. Here, first-principles density functional theory was used to examine how compressive and tensile strain from −4 % to +4 % alters the structural, electronic, optical and mechanical properties of the cubic lead-free halide perovskite $Ca_3BiBr_3$. Unstrained $Ca_3BiBr_3$ has a direct PBE band gap of 1.630 eV at $\Gamma$. Compression lowers the gap to 1.34 eV at −4 %, while tension raises it to 1.82 eV at +4 %. The dielectric function and absorption coefficient show strong visible absorption, $1.3 \times 10^5$ to $2.6 \times 10^5$ $cm^{-1}$ between 400 and 550 nm at every strain, in line with the Bi-6p and Ca-3d character of the band edges. The unstrained lattice is dynamically stable, every strained cell meets the Born criteria, and 4 % compression makes the crystal ductile. Al/FTO/CdS/$Ca_3BiBr_3$/Au cells, with CdS as the electron transport layer, were then simulated in SCAPS-1D for different absorber thicknesses, doping levels and defect densities. The best of the five strained cells, at −4 % strain with a 0.8 µm absorber at 300 K, reached a fill factor (FF) of 87.53 %, a short-circuit current density ($J_{SC}$) of 32.61 mA $cm^{-2}$, an open-circuit voltage ($V_{OC}$) of 0.959 V and a power conversion efficiency (PCE) of 27.37 %, compared with 20.32 % for the unstrained cell. These results make compressed $Ca_3BiBr_3$ worth further study as a lead-free absorber for photovoltaic and optoelectronic devices.

## 1. Introduction

Global demand for electricity keeps rising. To help meet it, a large share of materials research now aims at absorbers that convert sunlight at low cost and keep working for many years. Halide perovskites have become one of the most studied light harvesters for this purpose [1]. Their band gap can be tuned, they tolerate defects, they absorb light strongly, and their carriers are mobile and diffuse over long distances [2]. Many cubic inorganic perovskites, among them $CsCaBr_3$ [3] and $RbSrM_3$ (M = Cl, Br) [4], have therefore been examined from first principles for photovoltaic and optoelectronic use. Lead-free $CsSnI_3$, for example, has been assessed by combining density functional theory (DFT) with device simulation [5], and a simulated cell with two perovskite absorber layers is predicted to exceed 30 % [6].

Compounds of the type $A_3BX_3$ form a distinct group within this family. In these lead-free halide perovskites A is a divalent alkaline-earth cation, B a group-15 element that formally carries a charge of 3−, and X a halide [7]. Tang et al. generated a large set of such cubic compounds by atomic-position splitting [8]. Each of the three sites can be substituted, so the properties of an $A_3BX_3$ compound can be adjusted by exchanging the alkaline-earth cation, the pnictogen or the halide.

Perovskite absorbers need only thin films. In a mixed-halide perovskite, electrons and holes diffuse more than 1 µm, an order of magnitude farther than the absorption depth [9], so a film under a micrometre thick can absorb the light and still deliver the charge to the contacts. The first perovskite solar cell converted 3.8 % of the incident sunlight in 2009 [10], and an inverted perovskite cell has since reached a certified power conversion efficiency (PCE) of 26.96 % [11]. Most of these devices use hybrid organic–inorganic absorbers, whose limited thermal stability is usually traced to the volatile organic cation [12]. Replacing that cation with $Cs^+$ gives all-inorganic perovskites with better compositional and chemical stability [2]. Caesium lead halides $CsPbI_xBr_{3-x}$ have become the leading inorganic absorbers, and their efficiencies rose steeply within two years [13]. $CsPbI_3$ has the narrowest gap of the series, 1.73 eV [12], and $\alpha$-$CsPbI_3$ cells have reached 17 % [14]. At room temperature, however, the black perovskite phase of $CsPbI_3$ turns into a yellow non-perovskite phase [15], and keeping it black takes careful processing [16] or additives such as bismuth [17]. Replacing iodide with bromide improves the stability in air, but $CsPbBr_3$ absorbs only above about 2.35 eV [12]. Interface engineering has improved $CsPbBr_3$ cells [18], yet the best planar device reported in 2019, made with a modified spin-coating process, reached 8.79 % [19]. Phase stability therefore remains the main weakness of all-inorganic perovskite cells. Doping offers another way to adjust these materials, and first-principles studies have used it to tune the electronic and optical properties of $BaZrS_3$ [20], zirconate perovskites [21] and $BaTiO_3$ [22].

Strain offers a further handle on these properties. Compressing or stretching a perovskite lattice changes its bond lengths and angles, which moves the band edges and alters ion migration and phase stability [23]. In $CsSnI_3$ and $CsPbI_3$, biaxial strain within ±3 % shifts the gap by several tenths of an electronvolt [24]. Real films are seldom free of strain. Mismatched thermal expansion between film and substrate during annealing leaves hybrid perovskite films under in-plane tensile strain, and this strain speeds up their degradation under light because it eases ion migration [25]. Compressive strain does the opposite: it raises the activation energy for ion migration and makes the films more stable [26]. Zhu et al. raised the certified efficiency of their cells to 20.7 % by controlling the residual strain gradient in mixed-halide films [27]. Encapsulation protects a cell against moisture, oxygen and ultraviolet light, whereas strain-related degradation starts inside the film itself [25].

Over the past few years the $A_3BX_3$ family has attracted considerable interest as a source of lead-free absorbers. First-principles studies have followed how strain changes the electronic and optical properties of $Sr_3PBr_3$ [28], $Sr_3AsCl_3$ [29] and $Sr_3AsX_3$ [30], and have described the structural, electronic and optical properties of $Sr_3AsI_3$ [31]. Calculations of this kind, often combined with device simulation, are a quick way to screen lead-free absorbers before they are made [32] and to judge how close their cells might come to the Shockley–Queisser limit [33]. They are now widely used for perovskites, from the halides $CsBI_2Br$ (B = Sn, Ge, Pb) [34], $KBX_3$ [35], $KGeI_{3-x}Br_x$ [36] and $Cs_2AgBiX_6$ [37] to oxides such as $ACoO_3$ [38], and they have been used to map the conditions under which inorganic perovskite cells perform well [39].

$Ca_3BiBr_3$ is a promising member of this family. Tang et al. placed it on the convex hull ($E_{hull} = 0$) in the cubic $Pm\bar{3}m$ structure, with a lattice constant of 6.197 Å and an HSE06+SOC gap of 1.9875 eV [8], so it is predicted to be thermodynamically stable. GGA-PBE gives a direct gap of 1.491 eV at $\Gamma$ and $a = 6.168$ Å [40], not far from the 1.34 eV at which the Shockley–Queisser efficiency peaks [41], and Hossain et al. studied the suitability of the whole $Ca_3BiX_3$ series (X = F, Cl, Br, I) for optoelectronic devices [42]. The compound contains no lead. Bismuth, its heaviest element, is far less toxic than lead [43], so $Ca_3BiBr_3$ avoids the toxicity problem of lead-based absorbers [44]. To our knowledge, no study has reported how $Ca_3BiBr_3$ responds to strain or pressure. The closest work treats cubic $Ca_3BiI_3$, whose PBE gap falls from 1.265 eV to 0.100 eV under hydrostatic pressure up to 20 GPa, and it covers compression only [45]. Trends found for compounds of the lighter pnictides need not carry over to $Ca_3BiBr_3$, because $Bi^{3-}$ is the largest and most polarisable pnictide anion of the family.

In the simulated cells, CdS serves as the electron transport layer on a fluorine-doped tin oxide (FTO) front electrode. CdS has a gap of about 2.4 eV and has long been the standard n-type window layer of CdTe thin-film cells, because a wide-gap window lets most of the light through to the absorber [46]. It is also a common electron transport layer in device simulations of new absorbers, including $MoS_2$ [47] and the $A_3BX_3$ compound $Ca_3NI_3$, which Reza et al. modelled in an Al/FTO/CdS/$Ca_3NI_3$/Ni cell [48].

Together with the p-type $Ca_3BiBr_3$ absorber, the n-type CdS layer forms the junction that separates the photogenerated carriers and sends electrons to the FTO front contact and holes to the Au back contact.

This paper reports a first-principles study of the cubic lead-free halide perovskite $Ca_3BiBr_3$ under compressive and tensile strain between −4 % and +4 %, together with simulations of solar cells that use the strained crystals as absorbers. We follow the structural, electronic, optical and mechanical properties with GGA-PBE DFT and check stability through the phonon spectrum of the unstrained crystal and the Born criteria at each strain. The band structures and densities of states give the gap and the orbital character of the band edges, and the dielectric function gives the absorption coefficient and the reflectivity. The strained absorbers are then placed in Al/FTO/CdS/$Ca_3BiBr_3$/Au cells simulated with SCAPS-1D. After comparing the five strains in one baseline cell, we vary the absorber thickness, its acceptor and defect densities, the CdS layer, the interface defect density, the series and shunt resistances, the operating temperature and the work function of the back contact, and examine the current–voltage and quantum-efficiency characteristics of the cells.

## 2. Computational details and device simulation

The calculations combine first-principles density functional theory (DFT) with norm-conserving pseudopotentials (NC-PP) for the interaction between electrons and ions [49]. Exchange and correlation were treated in the generalised gradient approximation (GGA) of Perdew, Burke and Ernzerhof (PBE), which we used for the structural, electronic and optical properties of $Ca_3BiBr_3$ [50]. All DFT calculations were run with the plane-wave code CASTEP [51]. The Kohn–Sham orbitals were expanded in plane waves up to 880 eV, and the Brillouin zone was sampled with a $4 \times 4 \times 4$ Monkhorst–Pack grid [52], the same grid that we used for the band structures and partial densities of states. Both values were chosen from convergence tests on the total energy of the unstrained cell. Self-consistent field cycles were converged to $5 \times 10^{-7}$ eV per atom [53]. The seven-atom cell was relaxed with the Broyden–Fletcher–Goldfarb–Shanno (BFGS) algorithm [54] until the energy change fell below $5 \times 10^{-6}$ eV per atom, the residual force below 0.01 eV $Å^{-1}$, the residual stress below 0.02 GPa and the largest ionic displacement below $5 \times 10^{-4}$ Å. The relaxed lattice constant, $a_0 = 6.1625$ Å, is the reference for all strained cells.

Lattice dynamics of the relaxed, unstrained cell were computed with the finite-displacement method [55], using Fourier interpolation on a q-vector grid with a spacing of 0.05 $Å^{-1}$ and a convergence tolerance of $10^{-5}$ eV $Å^{-2}$. The phonon dispersion was plotted along Γ–X–M–Γ–R–X–R–M, and the phonon density of states was taken on a $4 \times 4 \times 4$ q-mesh. The elastic constants $C_{11}$, $C_{12}$ and $C_{44}$ of each cell were obtained from the stress–strain method of CASTEP with four strain steps of up to 0.003. The bulk and shear moduli $B$ and $G$ are Voigt–Reuss–Hill averages [56], and Young’s modulus and Poisson’s ratio follow from $Y = 9BG/(3B + G)$ and $\nu = (3B - 2G)/[2(3B + G)]$.

The optical response was derived from the complex dielectric function (Section 3.3), whose spectrum shows at which photon energies the crystal absorbs and how much of the visible light it takes up. Homogeneous bulk strain was produced by scaling all three lattice parameters of the relaxed cell by the same factor, so that the cell remains cubic at every strain level. The strain is defined as [57]

$$\varepsilon = (a_{\text{strained}} - a_{\text{relaxed}}) / a_{\text{relaxed}} \times 100\ \% \tag{1}$$

where $a_{\text{relaxed}} = 6.1625$ Å belongs to the relaxed cell and $a_{\text{strained}}$ to the strained one. Positive $\varepsilon$ stands for tension and negative $\varepsilon$ for compression. We studied $\varepsilon$ = −4, −2, 0, +2 and +4 %, which takes the lattice parameter from 5.9160 to 6.4090 Å. Band structures, densities of states, optical spectra and elastic constants were calculated for every strained cell with the settings given above.

The solar cells were modelled with SCAPS-1D (version 3.3.09), the one-dimensional Solar Cell Capacitance Simulator written at the Department of Electronics and Information Systems (ELIS) of Ghent University, Belgium [58]. SCAPS-1D solves Poisson’s equation (2), the continuity equations of electrons and holes (3, 4) and the drift–diffusion expressions for their current densities (5, 6), which together describe the carriers in every layer. The fill factor and the power conversion efficiency follow from Eqs. (7) and (8) [59].

$$\partial^2\psi/\partial x^2 = -(q/\varepsilon_0\varepsilon_r)\,[p(x) - n(x) + N_D(x) - N_A(x) + p_t(x) - n_t(x)] \tag{2}$$

$$\partial n/\partial t = (1/q)\,\partial J_n/\partial x + G_n - R_n \tag{3}$$

$$\partial p/\partial t = -(1/q)\,\partial J_p/\partial x + G_p - R_p \tag{4}$$

$$J_n = qD_n\,\partial n/\partial x - q\mu_n n\,\partial\psi/\partial x \tag{5}$$

$$J_p = -qD_p\,\partial p/\partial x - q\mu_p p\,\partial\psi/\partial x \tag{6}$$

$$\mathrm{FF} = P_{max} / (V_{OC}J_{SC}) = V_{max}J_{max} / (V_{OC}J_{SC}) \tag{7}$$

$$\mathrm{PCE} = V_{OC}J_{SC}\mathrm{FF} / P_{in} \tag{8}$$

Here $\psi$ is the electrostatic potential, $n$ and $p$ are the free electron and hole densities, $n_t$ and $p_t$ the densities of trapped electrons and holes, $N_D$ and $N_A$ the ionised donor and acceptor densities, $D$ and $\mu$ the diffusion coefficients and mobilities, and $G$ and $R$ the generation and recombination rates. $P_{max}$ is the largest output power density, $V_{max}$ and $J_{max}$ are the voltage and current density at that point, and $P_{in}$ is the incident power density.

## 3. Results and discussion

### 3.1. Phonon dispersion and structural properties

$Ca_3BiBr_3$ crystallises in the cubic $Pm\bar{3}m$ space group (No. 221), and Fig. 1 shows its unit cell of seven atoms. Bi occupies the 1a site at (0, 0, 0), the three Ca atoms the 3d sites at (½, 0, 0) and the three Br atoms the 3c sites at (0, ½, ½). Every Bi sits at the centre of a regular octahedron of six Ca, and these $BiCa_6$ octahedra share their Ca corners to build the three-dimensional framework of this lead-free halide perovskite, with Br at the face centres. Each Ca is bonded to two Bi along one cube axis and to four Br in the plane normal to it, and the resulting $CaBi_2Br_4$ octahedra, drawn in Fig. 1(b), share corners as well as edges. With no free coordinates, the Ca–Bi and Ca–Br bonds are both exactly $a/2$ long, 3.081 Å in the relaxed crystal.

Table 1 gives, for each strain, the lattice constant, the cell volume and the total energy relative to the relaxed cell. Without strain, $a_0$ = 6.1625 Å and $V_0$ = 234.03 $Å^3$. Earlier PBE studies of $Ca_3BiBr_3$ reported 6.168 Å [40] and 6.17 Å [42], within 0.12 % of our value, and Tang et al. obtained 6.197 Å [8]. The relaxed cell has the lowest energy. Compression to −2 and −4 % raises it by 10.5 and 48.0 meV $atom^{-1}$, and tension to +2 and +4 % by 9.6 and 37.7 meV $atom^{-1}$, while the cell volume runs from 207.05 $Å^3$ at −4 % to 263.25 $Å^3$ at +4 %.

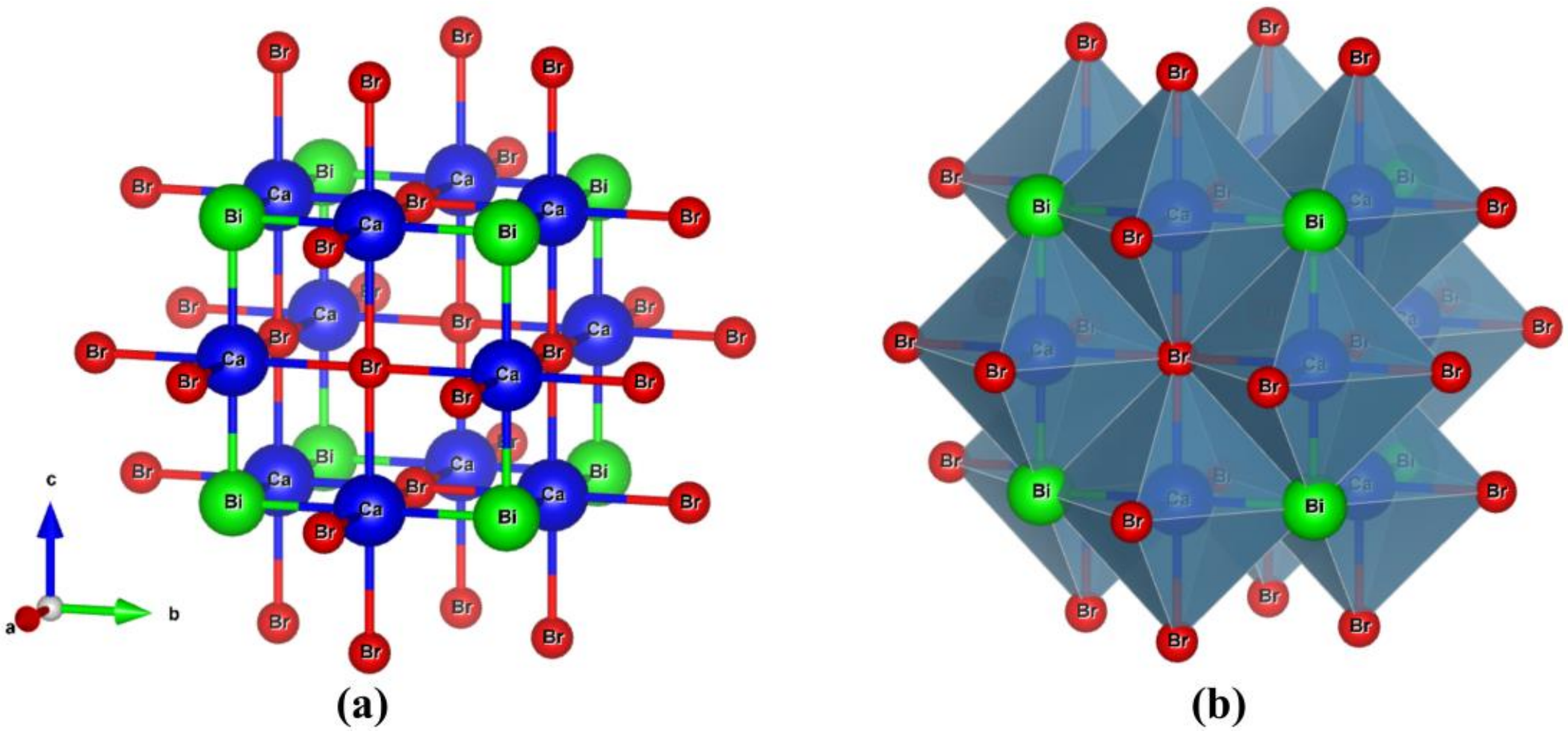

**Fig. 1.** (a) Ball-and-stick and (b) polyhedral views of cubic $Ca_3BiBr_3$ ($Pm\bar{3}m$). Bi (green) occupies the 1a site, Ca (blue) the 3d sites and Br (red) the 3c sites. The polyhedra in (b) are $CaBi_2Br_4$ octahedra.

**Table 1.** Lattice constant $a$, unit-cell volume $V$ and total-energy change $\Delta E_{tot}$ relative to the unstrained cell of $Ca_3BiBr_3$ at each strain $\varepsilon$ (GGA-PBE).

| $\varepsilon$ (%) | $a = b = c$ (Å) | $V$ ($Å^3$) | $\Delta E_{tot}$ (meV $atom^{-1}$) |
| --- | --- | --- | --- |
| −4 | 5.9160 | 207.05 | 48.0 |
| −2 | 6.0393 | 220.27 | 10.5 |
| 0 | 6.1625 | 234.03 | 0.0 |
| +2 | 6.2858 | 248.35 | 9.6 |
| +4 | 6.4090 | 263.25 | 37.7 |

Phonon dispersion describes how the energy of a lattice vibration changes with its wave vector, and it shows how the crystal vibrates and takes up heat. Before the phonon calculation, the atomic positions and the cell volume were fully relaxed [60]. Fig. 2 shows the dispersion of unstrained $Ca_3BiBr_3$ along Γ–X–M–Γ–R–X–R–M together with the phonon density of states. The seven atoms give 21 branches, three acoustic and 18 optical. Every branch keeps a real, positive frequency along the whole path, with no imaginary (negative) modes. With only positive eigenvalues of the dynamical matrix, the cubic lattice is dynamically stable, in line with earlier results for related $A_3BX_3$ compounds [61]. A gap between about 4.0 and 5.3 THz separates the three highest optical branches, which reach 7.8 THz at R, from the rest of the spectrum. Ca is much lighter than Br and Bi, so these high-frequency modes are mainly Ca vibrations, while the heavy Bi and Br atoms dominate the acoustic and low-lying optical branches.

## 3.2. Electronic properties

The electronic properties of a crystal follow from the energies and the distribution of its electrons. They determine how the crystal conducts charge and how it responds to light, and they are usually described through the band structure and the density of states [62]. Knowing them is the first step in judging a material for optoelectronic and energy devices.

We calculated the band structure of $Ca_3BiBr_3$ along the high-symmetry path Γ–X–M–Γ–R–X–R–M of the first Brillouin zone, with the valence band maximum (VBM) placed at 0 eV. Fig. 3 shows the result for the unstrained crystal together with the total and partial densities of states (TDOS and PDOS), and Fig. 4 shows the band structures under strain. In every case the VBM and the conduction band minimum (CBM) lie at Γ, so $Ca_3BiBr_3$ is a direct-gap semiconductor. Without strain the PBE gap is 1.630 eV, close to the 1.60 eV [42] and 1.491 eV [40] of earlier PBE calculations.

Compression brings the VBM and the CBM closer together, and the gap falls to 1.50 eV at −2 % and 1.34 eV at −4 %. Under tension the two edges move apart, and the gap widens to 1.74 eV at +2 % and 1.82 eV at +4 % (Table 2). The trend follows from the bond length. Compression shortens the Ca–Bi and Ca–Br bonds, the orbitals of neighbouring atoms overlap more, and the broadened valence and conduction bands approach each other. Tension stretches the bonds, narrows the bands and opens the gap. The same behaviour has been found in strain studies of other halide perovskites [63], and it allows the gap to be set for light absorption and device performance.

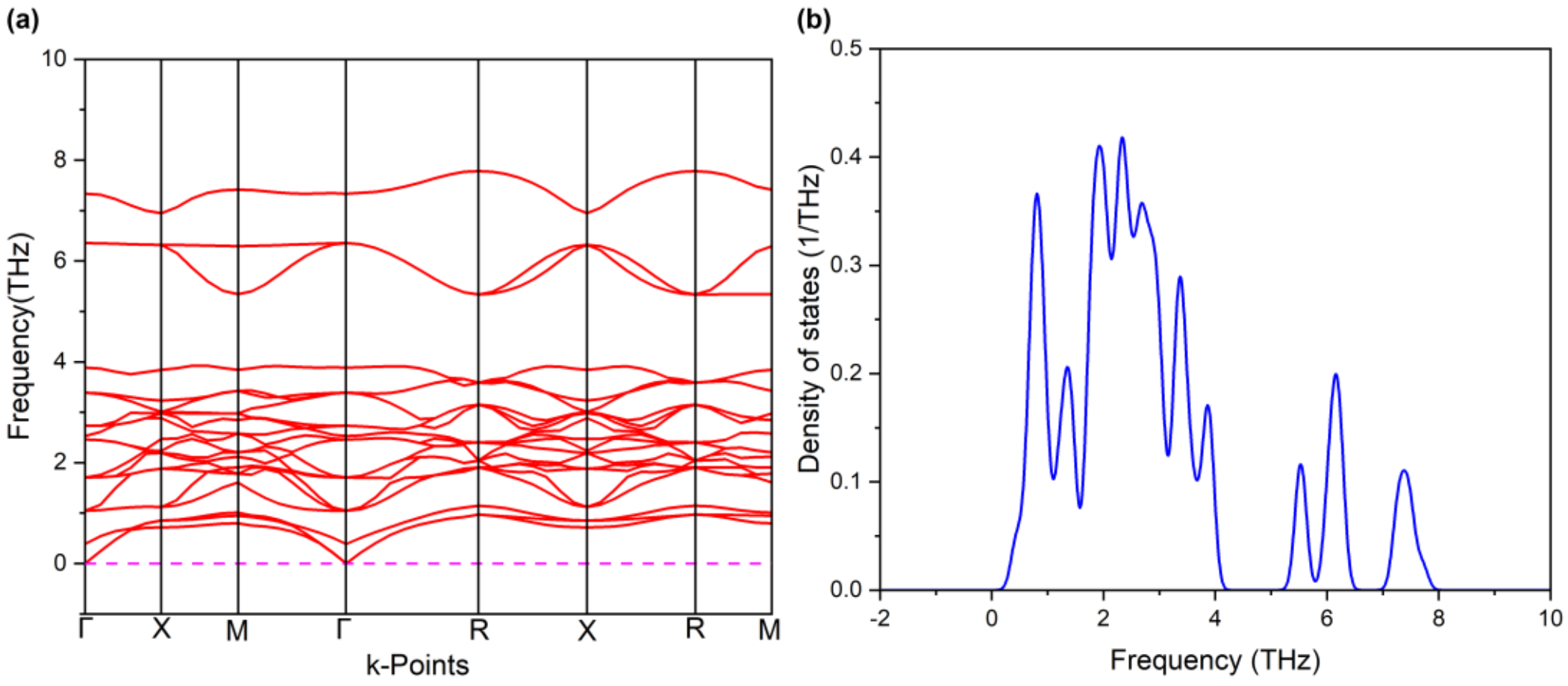

**Fig. 2.** (a) Phonon dispersion and (b) phonon density of states of unstrained $Ca_3BiBr_3$.

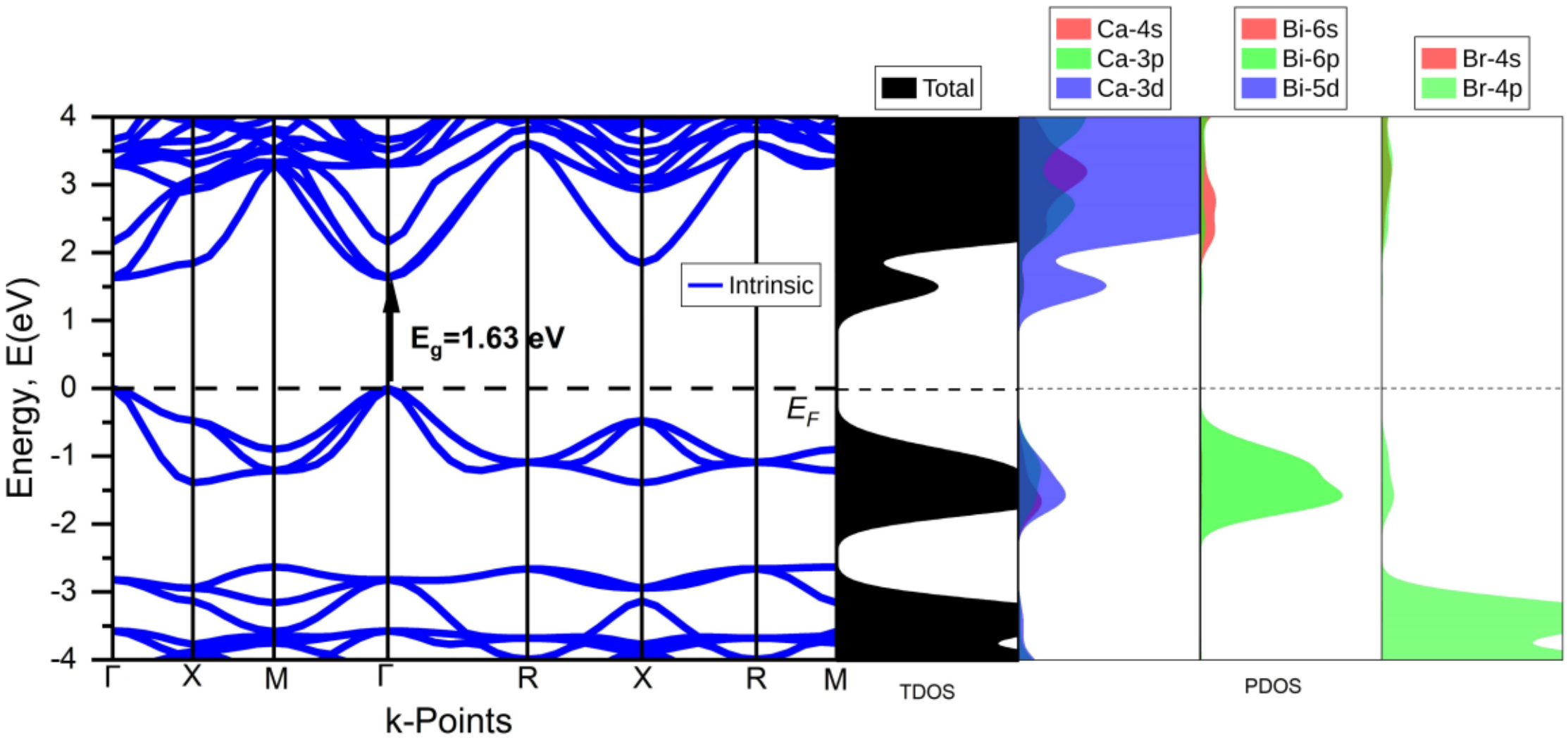

**Fig. 3.** Band structure, total density of states (TDOS) and partial densities of states (PDOS) of unstrained $Ca_3BiBr_3$ (GGA-PBE). The dashed line marks the Fermi level $E_F$.

The PDOS shows which elements and orbitals form the states on either side of the gap [64]. In the unstrained crystal (Fig. 3) the upper valence band consists mainly of Bi-6p states, with a smaller Ca-3d share, while Br-4p states dominate a separate group of bands below about −2.6 eV. The conduction band is built mainly from Ca-3d states. Ca states mix with Bi states throughout the valence band, which points to a partly covalent Ca–Bi bond. At the same time, electrons pass from Ca to the more electronegative Bi and Br. In ionic terms the gap lies between the filled Bi-6p states of $Bi^{3-}$ and the empty Ca-3d states of $Ca^{2+}$. This transition changes the orbital angular momentum by one and is dipole allowed, which makes the absorption rise steeply above the gap (Section 3.3). With little Br weight at either band edge, the gap is controlled by the corner-sharing $BiCa_6$ octahedra. The TDOS in Fig. 3 adds these contributions together and gives a fuller picture of the band structure [65].

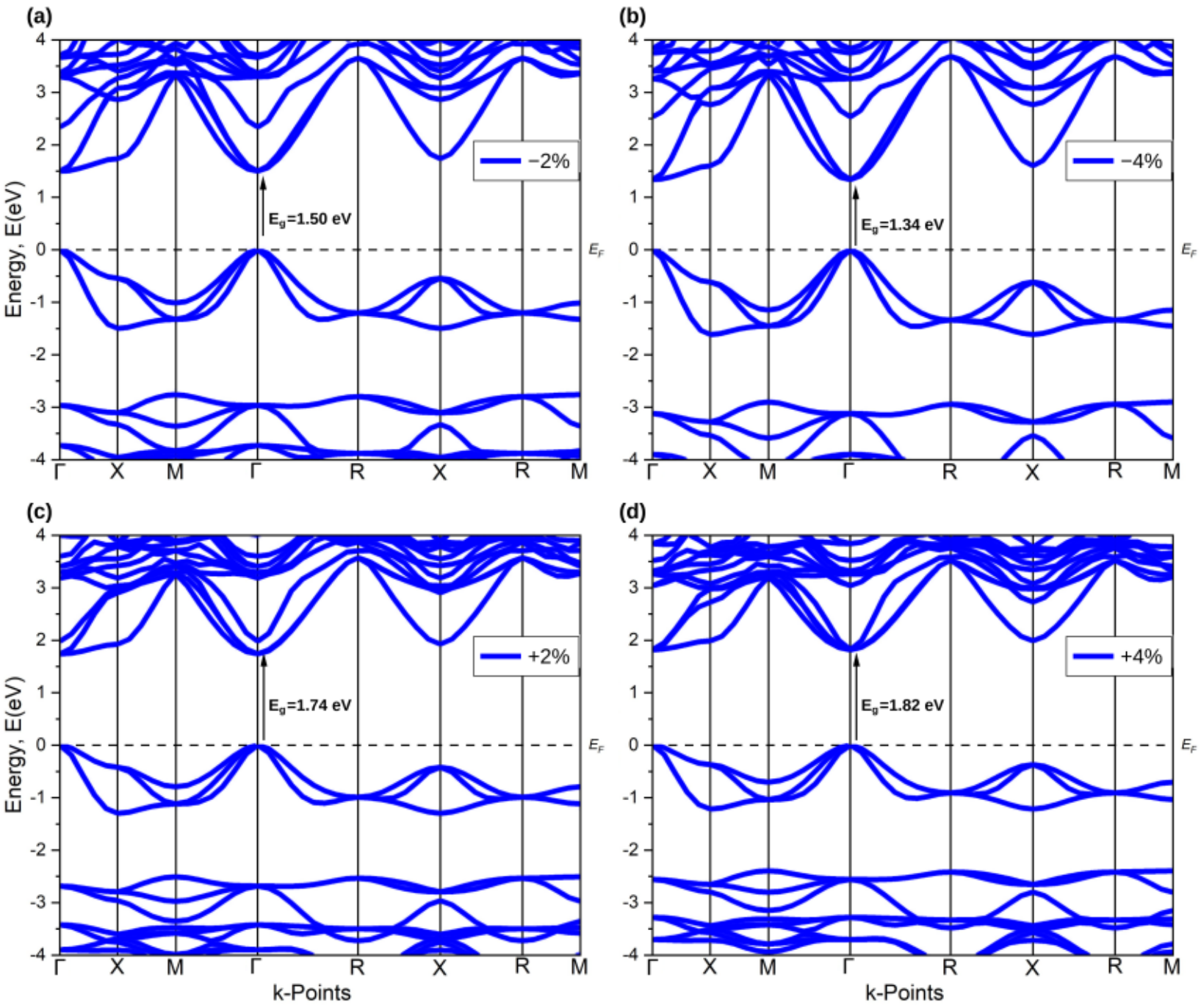

**Fig. 4.** Band structures of $Ca_3BiBr_3$ at (a) −2 %, (b) −4 %, (c) +2 % and (d) +4 % strain.

**Table 2.** Band gap $E_g$ (GGA-PBE) and nature of the gap of $Ca_3BiBr_3$ at each strain $\varepsilon$.

| $\varepsilon$ (%) | $E_g$ (eV) | Gap |
| --- | --- | --- |
| −4 | 1.34 | Direct (Γ–Γ) |
| −2 | 1.50 | Direct (Γ–Γ) |
| 0 | 1.630 | Direct (Γ–Γ) |
| +2 | 1.74 | Direct (Γ–Γ) |
| +4 | 1.82 | Direct (Γ–Γ) |

Fig. 5 presents the PDOS of $Ca_3BiBr_3$ under the four strains. The valence band maximum has the same character in every case and comes mainly from Bi-6p states, and Ca-3d states form the conduction band minimum at every strain. Strain therefore shifts and reshapes the PDOS peaks without changing the orbitals at the band edges. From +4 to −4 % the Bi-6p maximum moves further below the VBM, from −0.96 to −1.24 eV, and the two Br-4p peaks shift down by about 0.4 eV. Over the same range the first Ca-3d peak of the conduction band moves from 2.05 to 1.90 eV.

### 3.3. Optical properties

The optical properties of a perovskite come from the way it interacts with light, and the ease with which they can be tuned is one reason why these materials attract interest for optoelectronics. Whether a material suits solar cells and related devices can be judged from its dielectric function, absorption coefficient and reflectivity [66]. Strain changes the lattice parameter and so offers a way to adjust these quantities, and we followed them under compression (0 to −4 %) and tension (0 to +4 %). The dielectric function consists of a real part $\varepsilon_1(\omega)$ and an imaginary part $\varepsilon_2(\omega)$:

$$\varepsilon(\omega) = \varepsilon_1(\omega) + i\varepsilon_2(\omega) \tag{9}$$

$\varepsilon_2(\omega)$ was calculated from the momentum matrix elements between occupied and empty states [67], and $\varepsilon_1(\omega)$ was obtained from it by the Kramers–Kronig transformation [68]. Fig. 6(a) shows $\varepsilon_1$ at the five strains. Its value at zero frequency, $\varepsilon_1(0)$, is the electronic dielectric constant and describes how the crystal polarises in a static field. For unstrained $Ca_3BiBr_3$, $\varepsilon_1(0) = 5.70$. From there $\varepsilon_1$ climbs to a maximum of 7.35 at 1.80 eV, and then decreases, turning negative near 7.9 eV. Strain changes both the static value and the peak. Compression raises $\varepsilon_1(0)$ to 5.92 at −2 % and 6.21 at −4 % and moves the maximum to lower energy, reaching 7.85 at 1.62 eV for −4 %. Tension lowers $\varepsilon_1(0)$ to 5.54 and 5.43 at +2 and +4 % and shifts a weaker maximum to higher energy, 7.17 at 1.86 eV for +4 % (Table 3). A narrower gap thus gives a stronger, red-shifted peak and a wider gap a weaker, blue-shifted one.

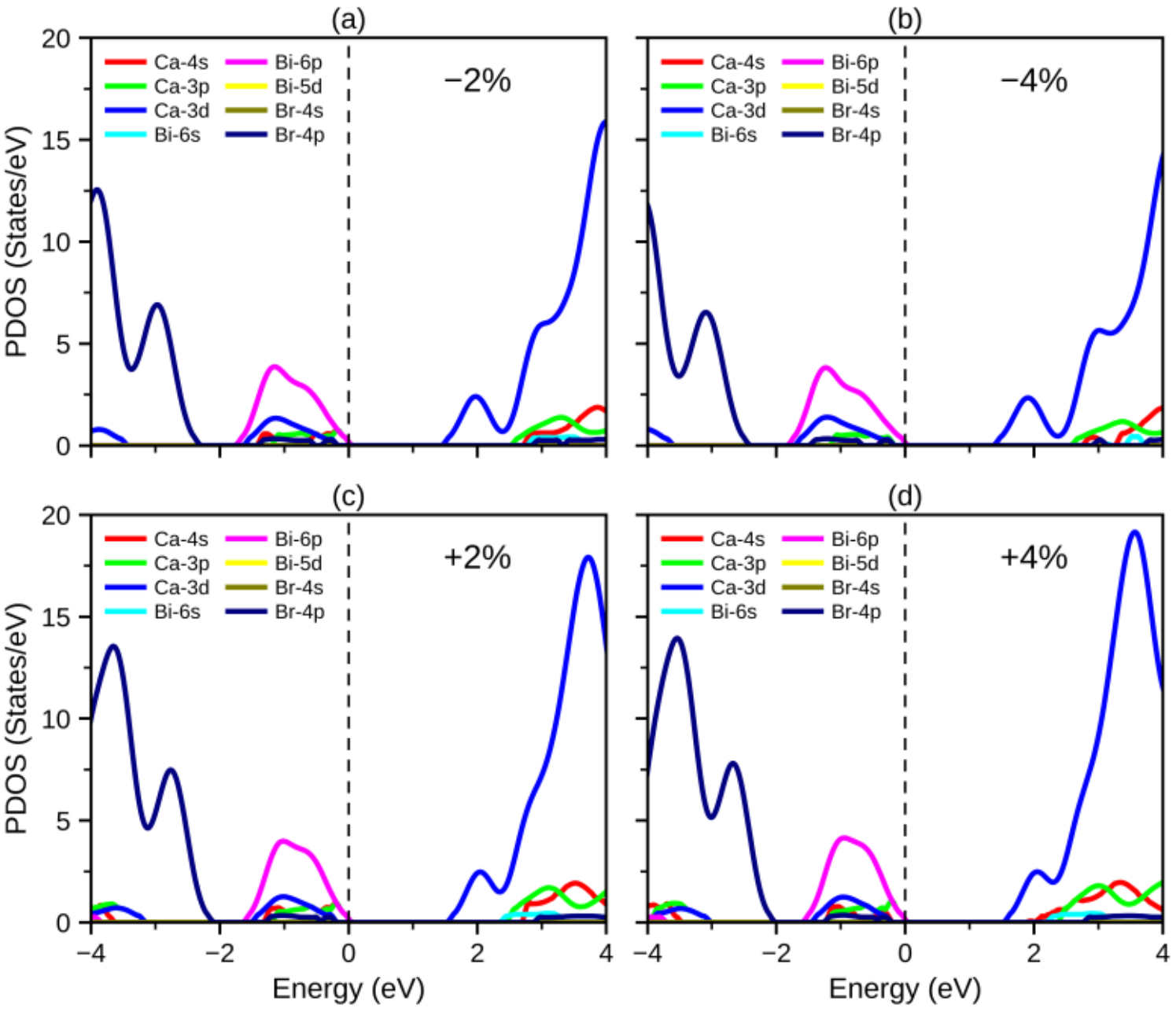

**Fig. 5.** Partial densities of states of $Ca_3BiBr_3$ at (a) −2 %, (b) −4 %, (c) +2 % and (d) +4 % strain.

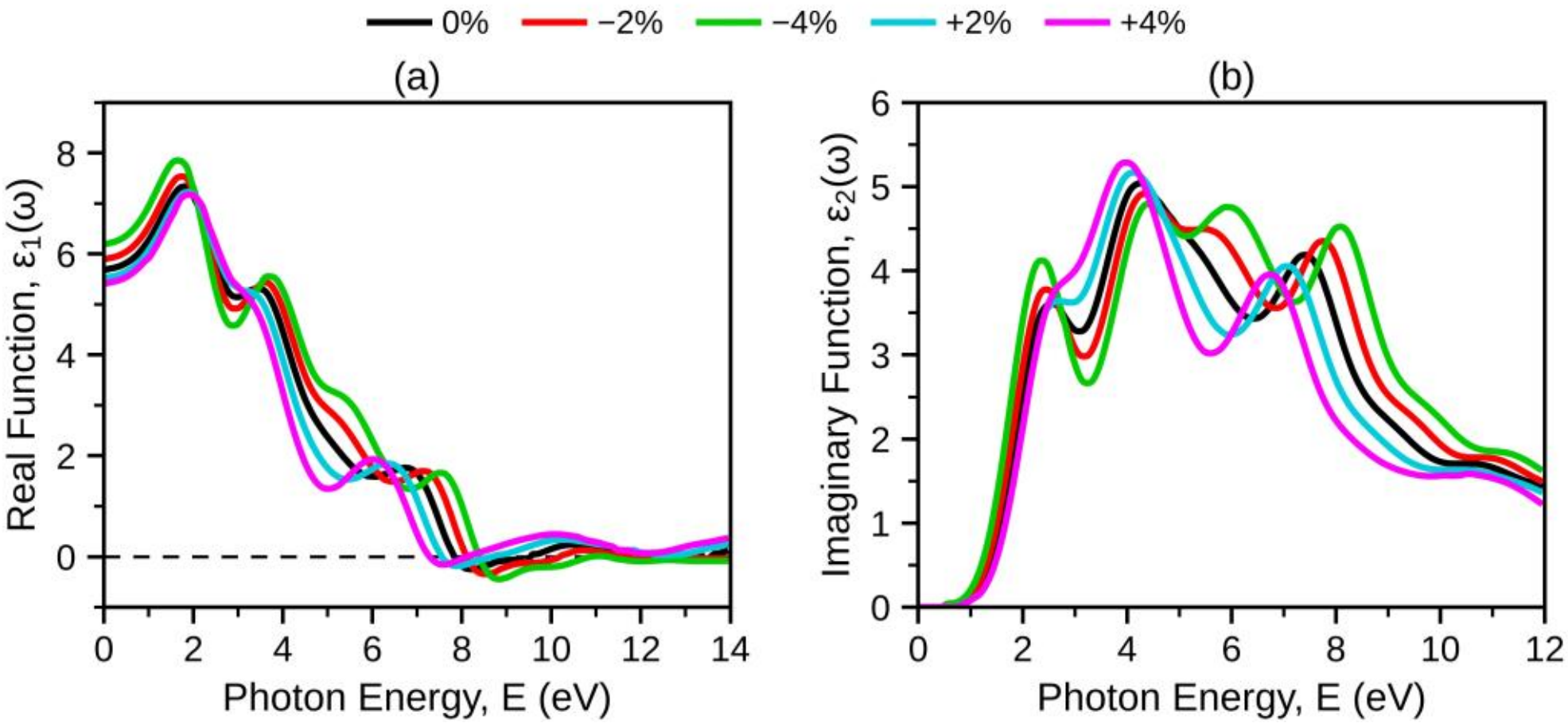

**Fig. 6.** (a) Real part $\varepsilon_1(\omega)$ and (b) imaginary part $\varepsilon_2(\omega)$ of the dielectric function of $Ca_3BiBr_3$ at strains from −4 % to +4 %.

Fig. 6(b) shows how the imaginary part of the dielectric function, $\varepsilon_2(\omega)$, changes with strain. This quantity describes how the crystal absorbs light and how much energy it takes from the field when electrons are excited into empty states [69]. $\varepsilon_2$ sets in at the band gap and shapes the absorption spectrum of $Ca_3BiBr_3$, and Table 3 lists its strongest peak at each strain. For the unstrained crystal $\varepsilon_2$ has a maximum of 5.04 at 4.21 eV. The weak tail below the gap comes from the Gaussian broadening of the spectra. The onset of $\varepsilon_2$ moves to lower photon energy (red shift) under compression and to higher energy (blue shift) under tension, in step with the gap. For compressive strains of −2 and −4 % the strongest peak lies at 4.30 and 4.37 eV, with heights of 4.91 and 4.78, whereas for tensile strains of +2 and +4 % it lies at 4.09 and 3.98 eV, with heights of 5.17 and 5.29. Strain can therefore be used to adjust the absorption spectrum of $Ca_3BiBr_3$.

The absorption coefficient $\alpha$ measures how strongly the crystal takes up light of a given wavelength [70]; in a real film it also depends on the purity and crystal quality of the layer. Fig. 7(a) plots $\alpha$ against wavelength. For the unstrained crystal $\alpha$ peaks at $1.09 \times 10^6$ $cm^{-1}$ near 157 nm and falls across the visible range, from $2.2 \times 10^5$ $cm^{-1}$ at 400 nm to about $6 \times 10^4$ $cm^{-1}$ at 700 nm. Compression raises the ultraviolet maximum to $1.26 \times 10^6$ $cm^{-1}$ at −4 %, and tension lowers it to $9.5 \times 10^5$ $cm^{-1}$ at +4 % (Table 3). At longer wavelengths compression gives the stronger absorption, with $\alpha = 1.8 \times 10^5$ $cm^{-1}$ at 550 nm for −4 % against $1.3 \times 10^5$ $cm^{-1}$ for +4 %. In contrast, at shorter wavelengths tension gives the stronger absorption, with $2.6 \times 10^5$ $cm^{-1}$ at 400 nm for +4 % against $1.9 \times 10^5$ $cm^{-1}$ for −4 %.

The reflectivity gives the share of incident light that is sent back from the surface. Besides the wavelength and the angle of incidence, it depends on the composition of the crystal, its orientation and the state of its surface. Fig. 7(b) shows the reflectivity of $Ca_3BiBr_3$ at normal incidence. Between 380 and 750 nm it stays between 0.18 and 0.24 at every strain. Compression raises the long-wavelength reflectivity slightly, to 0.204 at −4 %, in line with the larger $\varepsilon_1(0)$, and tension lowers it to 0.178 at +4 %.

**Table 3.** Optical parameters of $Ca_3BiBr_3$ at each strain $\varepsilon$: static dielectric constant $\varepsilon_1(0)$, maxima of $\varepsilon_1$ and $\varepsilon_2$ and the photon energies at which they occur, and maximum absorption coefficient $\alpha_{max}$ with its wavelength, read from the spectra in Figs. 6 and 7.

| $\varepsilon$ (%) | $\varepsilon_1(0)$ | $\varepsilon_{1,max}$ | $E$ at $\varepsilon_{1,max}$ (eV) | $\varepsilon_{2,max}$ | $E$ at $\varepsilon_{2,max}$ (eV) | $\alpha_{max}$ ($10^6$ $cm^{-1}$) | $\lambda$ at $\alpha_{max}$ (nm) |
| --- | --- | --- | --- | --- | --- | --- | --- |
| −4 | 6.21 | 7.85 | 1.62 | 4.78 | 4.37 | 1.26 | 145 |
| −2 | 5.92 | 7.53 | 1.71 | 4.91 | 4.30 | 1.16 | 150 |
| 0 | 5.70 | 7.35 | 1.80 | 5.04 | 4.21 | 1.09 | 157 |
| +2 | 5.54 | 7.26 | 1.84 | 5.17 | 4.09 | 1.02 | 165 |
| +4 | 5.43 | 7.17 | 1.86 | 5.29 | 3.98 | 0.95 | 172 |

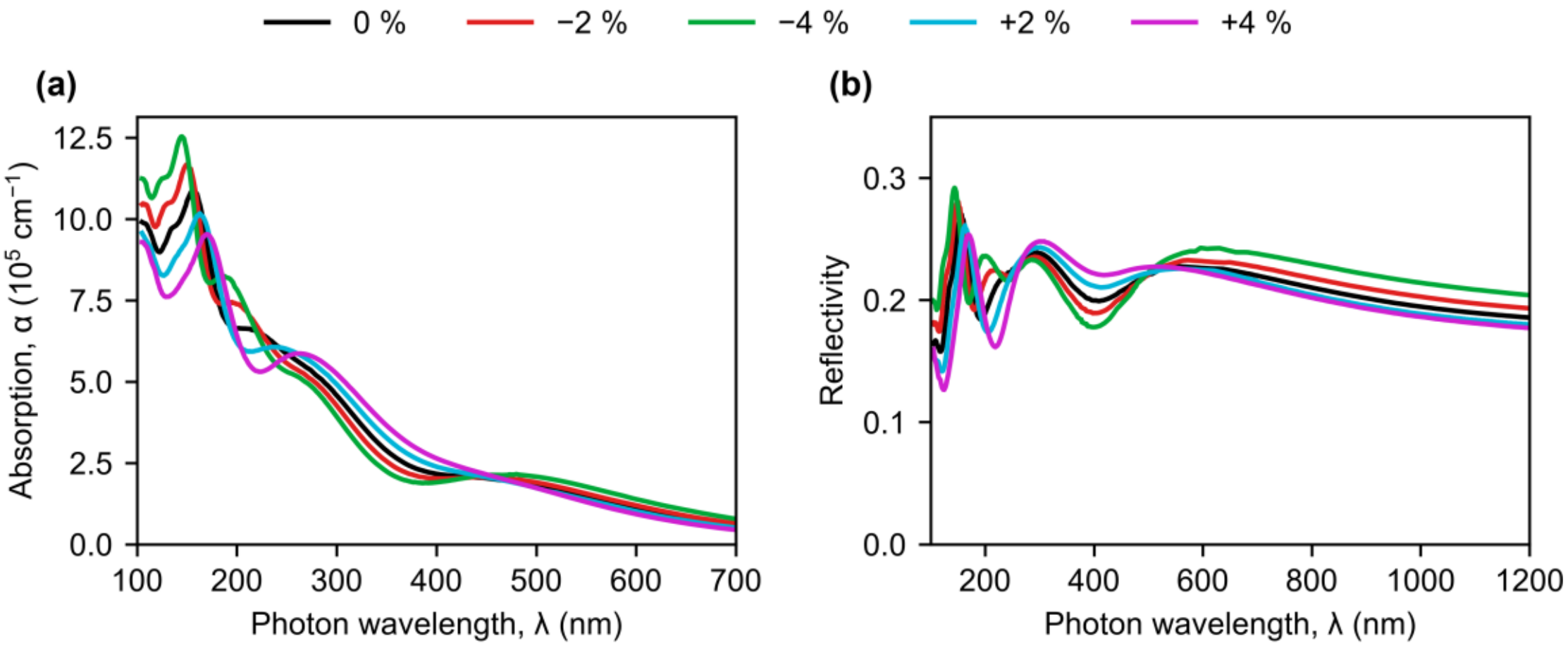

**Fig. 7.** (a) Absorption coefficient and (b) reflectivity of $Ca_3BiBr_3$ as functions of wavelength at strains from −4 % to +4 %, obtained from the dielectric function in Fig. 6.

Strain therefore acts on the dielectric function and the absorption mainly through the band structure. Compression lowers the gap, moves the absorption edge to longer wavelengths and strengthens the absorption in the red and near infrared, which suits a single-junction absorber. Tension widens the gap, moves the edge to shorter wavelengths and raises the absorption below about 450 nm. Strain can thus match the absorption of $Ca_3BiBr_3$ to the CdS layer of an FTO/CdS/$Ca_3BiBr_3$ cell, in which part of the short-wavelength light is absorbed in CdS and the rest of the spectrum is left to the absorber.

### 3.4. Mechanical properties

The mechanical properties of $Ca_3BiBr_3$ were examined mainly to see whether the lattice stays stable under strain, which matters for keeping the absorber layer intact while it is grown and while the solar cell is in use. For a cubic crystal, mechanical stability requires the elastic constants to satisfy the Born criteria [71]:

$$C_{11} > 0, C_{44} > 0, C_{11} + 2C_{12} > 0, C_{11} - C_{12} > 0 \tag{10}$$

The elastic constants of the unstrained cell and of every strained cell meet all four conditions (Table 4), so $Ca_3BiBr_3$ is mechanically stable over the whole range from −4 to +4 %. Most of the change under strain comes from $C_{11}$, which triples from 35.71 GPa at +4 % to 108.18 GPa at −4 %, whereas $C_{44}$ changes by only 6 %. From the $C_{ij}$ we derived the bulk modulus $B$, the shear modulus $G$, Young’s modulus $Y$ and Poisson’s ratio $\nu$, which are listed in Table 5. $B$, $G$ and $Y$ express how stiff the crystal is and how strongly it resists changes of volume and shape. All three grow under compression: from +4 to −4 % $B$ rises from 16.73 to 45.91 GPa, $G$ from 13.82 to 23.63 GPa and $Y$ from 32.51 to 60.52 GPa, so the compressed lattice is stiffer and harder to deform. Tension has the opposite effect and softens the crystal, which then resists both kinds of deformation less.

**Table 4.** Elastic constants $C_{ij}$ (GPa) of $Ca_3BiBr_3$ at each strain $\varepsilon$ and the Born stability criteria.

| $\varepsilon$ (%) | $C_{11} > 0$ | $C_{12}$ | $C_{44} > 0$ | $C_{11} + 2C_{12} > 0$ | $C_{11} - C_{12} > 0$ |
| --- | --- | --- | --- | --- | --- |
| −4 | 108.18 | 14.77 | 14.42 | 137.72 | 93.41 |
| −2 | 84.18 | 12.35 | 14.34 | 108.88 | 71.83 |
| 0 | 64.09 | 10.52 | 13.91 | 85.13 | 53.57 |
| +2 | 48.45 | 8.49 | 13.71 | 65.43 | 39.96 |
| +4 | 35.71 | 7.24 | 13.55 | 50.19 | 28.47 |

**Table 5.** Bulk modulus $B$, shear modulus $G$, Young’s modulus $Y$, Pugh ratio $B/G$ and Poisson’s ratio $\nu$ of $Ca_3BiBr_3$ at each strain $\varepsilon$.

| $\varepsilon$ (%) | $B$ (GPa) | $G$ (GPa) | $Y$ (GPa) | $B/G$ | $\nu$ |
| --- | --- | --- | --- | --- | --- |
| −4 | 45.91 | 23.63 | 60.52 | 1.942 | 0.280 |
| −2 | 36.30 | 20.93 | 52.66 | 1.734 | 0.258 |
| 0 | 28.38 | 18.14 | 44.86 | 1.564 | 0.237 |
| +2 | 21.81 | 15.95 | 38.47 | 1.367 | 0.206 |
| +4 | 16.73 | 13.82 | 32.51 | 1.211 | 0.176 |

Pugh’s ratio $B/G$ and Poisson’s ratio $\nu$ are widely used to tell brittle from ductile behaviour. Following Pugh, a material with $B/G$ above 1.75 behaves in a ductile way [72], and the corresponding Poisson’s ratio is about 0.26 [73]. Without strain $B/G$ is 1.564 and $\nu$ is 0.237, and both fall further under tension, to 1.211 and 0.176 at +4 %, so the unstrained and the stretched crystals are brittle. Compression changes this. $B/G$ rises to 1.734 at −2 %, just below the limit, and to 1.942 at −4 %, well above it, so the crystal turns from brittle to ductile between −2 and −4 %. Poisson’s ratio follows the same trend, with 0.258 at −2 % and 0.280 at −4 %, and confirms the transition found from the Pugh ratio.

A solar cell does not need a ductile absorber to work, but ductility helps a thin film survive. A ductile layer is less likely to crack when it is grown on a substrate with a different lattice constant, when a flexible device is bent, or when the cell heats up and cools down during operation. The compressed lattice, which also gives the most efficient cells (Section 3.6), should therefore form the most durable absorber layer.

### 3.5. Device construction

Over the −4 to +4 % range, strain moves the gap of $Ca_3BiBr_3$ between 1.34 and 1.82 eV. This changes the part of the solar spectrum that the absorber can use. In the FTO/CdS/$Ca_3BiBr_3$ heterojunction studied here, the front electrode is fluorine-doped tin oxide (FTO), a transparent conducting oxide, and the n-type partner of the absorber is CdS, whose gap of about 2.4 eV lets most of the visible light through; CdS also serves as the electron transport layer. The short-wavelength part of the spectrum is absorbed partly in CdS, and the rest, from the visible to the near infrared, is left to $Ca_3BiBr_3$. We designed an Al/FTO/CdS/$Ca_3BiBr_3$/Au cell and simulated it with the absorber at +4, +2, 0, −2 and −4 % strain; only the absorber is strained, and the other layers keep their properties. Fig. 8(a) shows the structure, with a p-type $Ca_3BiBr_3$ absorber, an n-type CdS layer and the FTO window. The Al front contact has a work function of 4.20 eV, the value measured on Al(100) [74], and the Au back contact was assigned one of 5.47 eV. The results depend strongly on the latter value, as Section 3.12 shows. Light enters through the FTO side.

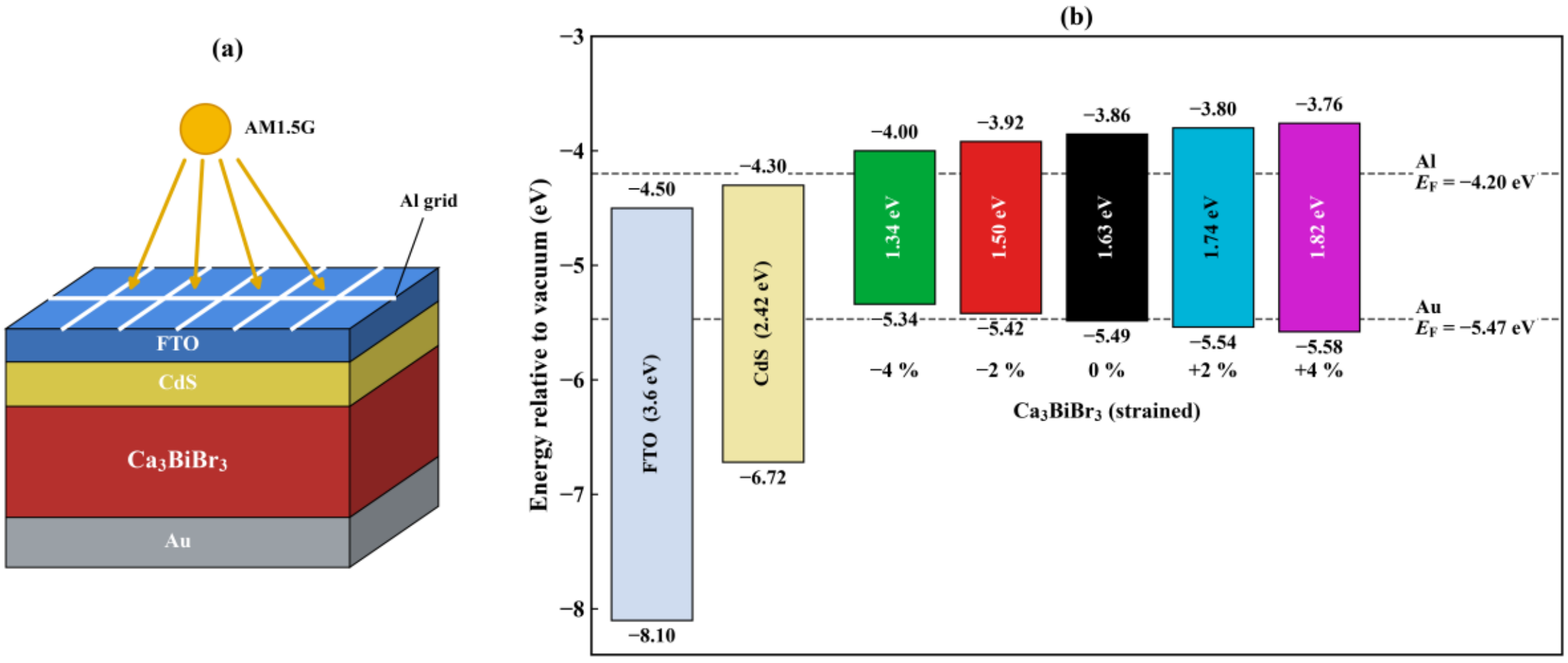

**Fig. 8.** (a) Structure of the Al/FTO/CdS/$Ca_3BiBr_3$/Au cell and (b) flat-band energy levels of FTO, CdS and $Ca_3BiBr_3$ at each strain relative to vacuum. Dashed lines mark the Fermi levels of Al and Au. The absorber levels are estimates from Eq. (12).

**Table 6.** Input parameters of the FTO, CdS and $Ca_3BiBr_3$ layers at 300 K. $E_g$, $\varepsilon_r$, $N_C$ and $N_V$ of $Ca_3BiBr_3$ are from this work (GGA-PBE), and $\chi$ is estimated from Eq. (12). The origin of the other values is given in the text.

| Parameter | FTO | CdS | $Ca_3BiBr_3$ (−4 %) | −2 % | 0 % | +2 % | +4 % |
| --- | --- | --- | --- | --- | --- | --- | --- |
| Thickness (nm) | 50 | 50 | 800 | 800 | 800 | 800 | 800 |
| $E_g$ (eV) | 3.6 | 2.42 | 1.34 | 1.50 | 1.630 | 1.74 | 1.82 |
| $\chi$ (eV) | 4.5 | 4.30 | 4.000 | 3.920 | 3.855 | 3.800 | 3.760 |
| $\varepsilon_r$ | 10 | 9.35 | 6.21 | 5.92 | 5.70 | 5.54 | 5.43 |
| $N_C$ ($cm^{-3}$) | $2 \times 10^{18}$ | $2.2 \times 10^{18}$ | $1.04 \times 10^{19}$ | $1.12 \times 10^{19}$ | $1.19 \times 10^{19}$ | $1.26 \times 10^{19}$ | $1.41 \times 10^{19}$ |
| $N_V$ ($cm^{-3}$) | $1.8 \times 10^{19}$ | $1.8 \times 10^{19}$ | $6.52 \times 10^{18}$ | $8.44 \times 10^{18}$ | $9.37 \times 10^{18}$ | $1.13 \times 10^{19}$ | $1.31 \times 10^{19}$ |
| $\mu_n$ / $\mu_p$ ($cm^2\ V^{-1}\ s^{-1}$) | 50 / 20 | 100 / 25 | 100 / 20 | 100 / 20 | 100 / 20 | 100 / 20 | 100 / 20 |
| $v_{th}$ ($cm\ s^{-1}$) | $10^7$ | $10^7$ | $10^7$ | $10^7$ | $10^7$ | $10^7$ | $10^7$ |
| $N_D$ ($cm^{-3}$) | $10^{18}$ | $10^{17}$ | 0 | 0 | 0 | 0 | 0 |
| $N_A$ ($cm^{-3}$) | 0 | 0 | $10^{18}$ | $10^{18}$ | $10^{18}$ | $10^{18}$ | $10^{18}$ |
| $N_t$ ($cm^{-3}$) | $10^{14}$ | $10^{12}$ | $10^{13}$ | $10^{13}$ | $10^{13}$ | $10^{13}$ | $10^{13}$ |

Table 6 lists the input parameters of the three layers and Table 7 those of the absorber/CdS interface. They include the thickness, band gap $E_g$, electron affinity $\chi$, relative permittivity $\varepsilon_r$, effective densities of states $N_C$ and $N_V$, electron and hole mobilities $\mu_n$ and $\mu_p$, thermal velocity $v_{th}$, donor and acceptor densities $N_D$ and $N_A$ and bulk defect density $N_t$. The FTO and CdS layers are the same in every cell. For the absorber, $E_g$ is the PBE gap of Section 3.2 and $\varepsilon_r$ is $\varepsilon_1(0)$ of Section 3.3. The effective densities of states at 300 K follow from the effective masses,

$$N_{C,V} = 2(2\pi m*_{e,h} k_B T / h^2)^{3/2} \tag{11}$$

where the masses were fitted to the band curvature near Γ along Γ–M and Γ–R ($E = \alpha k^2 + \beta k^4$, $m* = \hbar^2/2\alpha$), using the heaviest branch of each band edge and the harmonic mean of the two directions. Between −4 and +4 % strain $m*_e$ rises from 0.56 to 0.68 $m_0$ and $m*_h$ from 0.41 to 0.65 $m_0$. Because a periodic calculation gives no vacuum reference for the band edges, the electron affinity was estimated from the Mulliken electronegativity $X$ [75],

$$\chi = X - E_g/2 \tag{12}$$

with $X = 4.67$ eV, which reproduces the affinity of 3.92 eV that Biswas et al. used for a gap of 1.491 eV [40]. $\chi$ then runs from 4.00 eV at −4 % to 3.76 eV at +4 %. The absorber takes up light according to $\alpha = A(h\nu - E_g)^{1/2}$ with $A = 10^5\ cm^{-1}\ eV^{-1/2}$; the CdS layer absorbs by the same law with its own gap, and FTO is treated as transparent. All five absorbers have $\mu_n = 100\ cm^2\ V^{-1}\ s^{-1}$, $\mu_p = 20\ cm^2\ V^{-1}\ s^{-1}$, $N_t = 10^{13}\ cm^{-3}$ and $N_A = 10^{18}\ cm^{-3}$, the last chosen after studies of $Ca_3BiBr_3$ [40] and $Ca_3NCl_3$ [76] cells. All bulk defects are neutral, lie at midgap and have capture cross sections of $10^{-15}$ cm$^2$, and recombination through them and through the interface defects follows the Shockley–Read–Hall model. Eq. (12) has limits that carry over to the device results. With a fixed $X$, half of every change of the gap goes to each band edge and the midgap stays at −4.67 eV at all strains. Real band edges need not move symmetrically, and their absolute positions were not calculated here. The affinity, the band offsets and the contact barriers are therefore estimates. $N_C$ and $N_V$ are approximate as well, because the heaviest branch and the mean over two directions leave out the other branches that meet near Γ and the anisotropy of the bands. The value used for $\varepsilon_r$ is the electronic dielectric constant and does not contain the ionic contribution.

**Table 7.** Parameters of the $Ca_3BiBr_3$/CdS interface.

| Parameter | $Ca_3BiBr_3$/CdS |
| --- | --- |
| Defect type | Neutral |
| Energetic distribution | Single |
| Defect energy level | 0.6 eV above $E_V$ of $Ca_3BiBr_3$ |
| Total defect density ($cm^{-2}$) | $10^{10}$ (varied from $10^{10}$ to $10^{16}$) |
| Electron capture cross section $\sigma_e$ ($cm^2$) | $10^{-19}$ |
| Hole capture cross section $\sigma_h$ ($cm^2$) | $10^{-19}$ |
| Thermal velocity of electrons and holes ($cm\ s^{-1}$) | $10^7$ |
| Operating temperature (K) | 300 |

Carriers are generated according to the Beer–Lambert law under the AM1.5G spectrum (100 mW cm$^{-2}$). The surface recombination velocity is $10^7$ cm s$^{-1}$ for both carriers at both contacts, and the quantum efficiency was calculated at 0 V. Unless stated otherwise, the absorber is 0.8 µm thick, the temperature is 300 K, the series resistance $R_s$ is zero and the shunt resistance $R_{sh}$ is infinite. The −4 % absorber was used to study the absorber doping and defects, the CdS layer, the interface and the parasitic resistances, while the absorber thickness, the temperature (280 to 480 K, with $N_C$ and $N_V$ scaled as $T^{3/2}$) and the back-contact work function were varied at every strain. The simulated efficiency depends strongly on the mobilities, the recombination parameters and the contact properties, since these decide how many carriers reach the contacts and leave the cell, and we therefore took the absorber inputs from our DFT results wherever possible.

The absorber inputs thus have different origins. $E_g$ and $\varepsilon_r$ are DFT results, and $N_C$ and $N_V$ follow from masses fitted to the DFT bands. $\chi$ is an analytical estimate. $N_A$ follows earlier simulations [40,76], and the work function of Al is a measured value [74]. The mobilities, the thermal velocity, the bulk and interface defect densities, the capture cross sections and the surface recombination velocity are assumed. They were kept equal at all strains, although the effective masses change, and we know of no measurement of them for $Ca_3BiBr_3$. The baseline cell has no series resistance and no shunt path, so it leaves out the parasitic losses that Section 3.11 examines. At $N_A = 10^{18}$ cm$^{-3}$ the absorber is doped below $N_V$ at every strain and remains non-degenerate.

Fig. 8(b) shows the flat-band alignment of the layers, built with Anderson’s rule [77]. The conduction band edge $E_C$ of $Ca_3BiBr_3$ moves from −4.00 eV at −4 % to −3.76 eV at +4 %, and the valence band edge $E_V$ from −5.34 to −5.58 eV. The conduction band offset with CdS, $\Delta E_C = \chi_{abs} - \chi_{CdS}$, is −0.30 eV at −4 %, −0.445 eV at 0 % and −0.54 eV at +4 %. With this negative offset the conduction band steps down from the absorber to CdS (a cliff), and electrons cross into CdS without a barrier, while a valence band offset of 1.38 eV at −4 % and 1.14 eV at +4 % keeps holes out of CdS. At the back, the Fermi level of Au (−5.47 eV) lies 0.13 eV below $E_V$ of the −4 % absorber and 0.05 eV below that of the −2 % absorber. It is level with $E_V$ within 0.02 eV at 0 %, and at +2 and +4 % it lies above $E_V$, leaving hole barriers of 0.07 and 0.11 eV. At the front, the Fermi level of Al (−4.20 eV) lies above the FTO conduction band edge (−4.50 eV), so electrons leave the cell without a barrier. All of these values depend on the estimated $\chi$, and an error in $X$ would shift the levels of the five absorbers relative to CdS, Al and Au by the same amount.

Figs. 9(b–f) show the energy band diagrams of the five cells under illumination at short circuit. Light separates the electron and hole quasi-Fermi levels, Fn and Fp, which is the signature of photogenerated electron–hole pairs. How well the pairs are split depends on the field at the junction, and this is reflected in the band offsets. In the absorber bulk $E_V$ lies 0.05 to 0.07 eV below Fp. Because the absorber is doped ten times more heavily than CdS, most of the band bending falls in the CdS layer, 0.61 eV at −4 % and 0.75 eV at +4 %, whereas the drop on the absorber side is only 0.14 to 0.20 eV and confined to about 10 nm next to the interface. At the Au contact the bands of the absorber bend upwards by 0.18 eV at −4 %, 0.11 eV at −2 % and 0.04 eV at 0 %. This bending repels electrons from the metal and acts as a back-surface field. It disappears at +2 % and turns into a downward bend of 0.04 eV at +4 %, which draws electrons toward the contact. The size and sign of this bending follow from the difference between the work function of Au and $|E_V|$, and they are therefore as uncertain as $\chi$.

At open circuit (Fig. 10) the quasi-Fermi levels in the middle of the absorber are split by 0.957 eV at −4 % and 1.320 eV at +4 %, values that agree with $qV_{OC}$ within 12 meV at every strain.

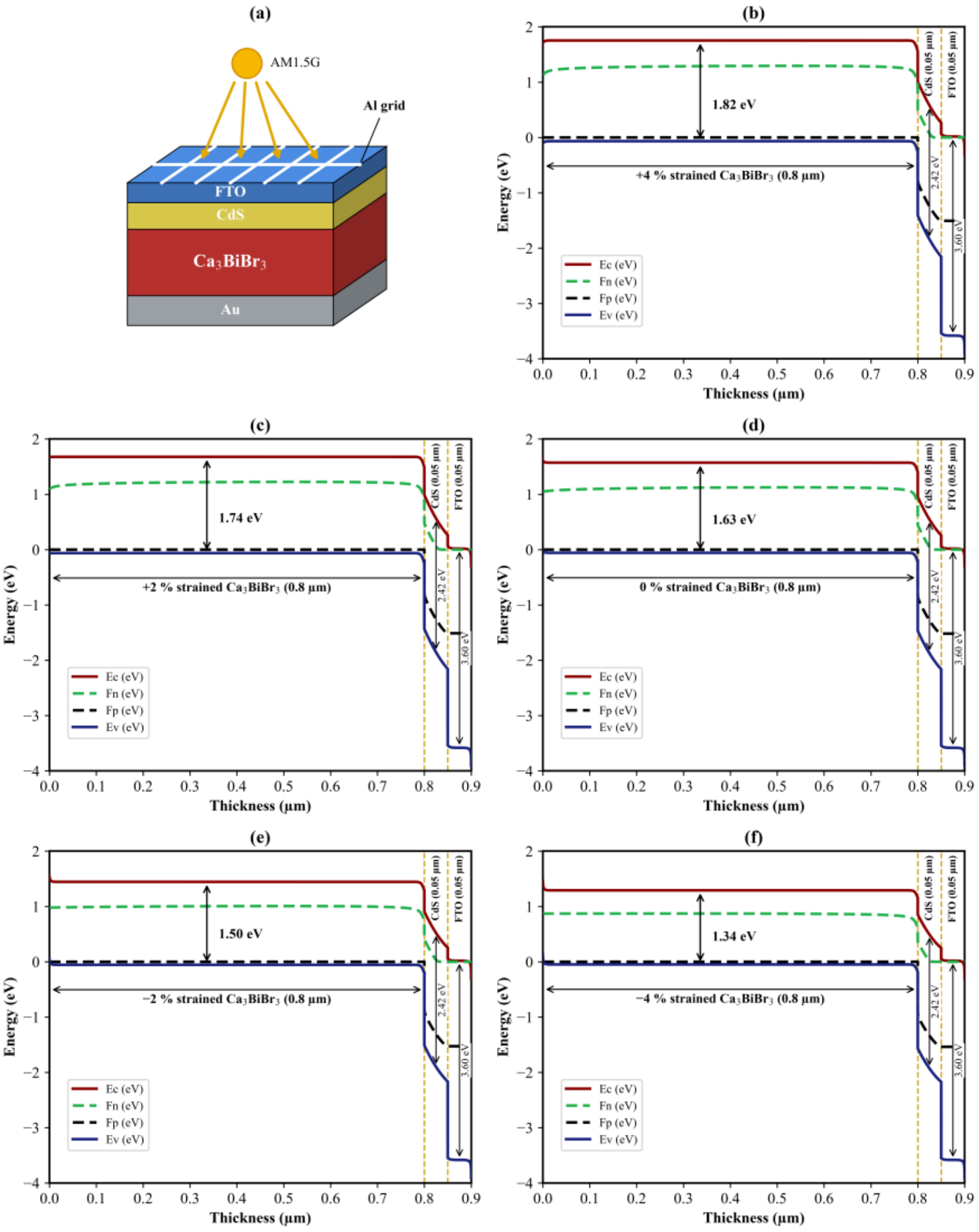

**Fig. 9.** (a) Device structure and (b–f) energy-band diagrams of the cell under AM1.5G illumination at short circuit for (b) +4 %, (c) +2 %, (d) 0 %, (e) −2 % and (f) −4 % strain. Ec and Ev are the band edges, and Fn and Fp are the electron and hole quasi-Fermi levels.

### 3.6. Influence of the absorber thickness

With all other parameters of Tables 6 and 7 fixed, we varied the absorber thickness from 0.2 to 2.0 µm at each strain (Fig. 11). A thicker absorber raises both the generation and the recombination of carriers [76]. In every cell the PCE increases with thickness, mostly through $J_{SC}$, and the order of the strains does not change. For −4 % strain $J_{SC}$ rises from 24.88 mA $cm^{-2}$ at 0.2 µm to 32.61 mA $cm^{-2}$ at 0.8 µm and 33.65 mA $cm^{-2}$ at 2.0 µm, and the PCE from 20.60 to 27.37 and 28.53 %. For +4 % strain $J_{SC}$ rises from 9.17 to 17.30 mA $cm^{-2}$ and the PCE from 9.84 to 19.78 % over the full range. $V_{OC}$ increases by 0.02 V at −4 % and by 0.06 to 0.07 V at the other strains, and FF stays between 83.4 and 88.2 %. These trends in $V_{OC}$ and FF agree with earlier simulations [78].

The −4 % cell saturates first. At 0.8 µm it already exceeds 95 % of its efficiency at 2.0 µm, whereas the other cells need 1.4 µm, and between 1.0 and 2.0 µm its PCE grows by only 0.81 percentage points, against 1.9 to 2.3 points for the others. We attribute this to the back-surface field of the −4 % cell, which keeps electrons away from the Au contact and leaves little to gain from a thicker layer. In the other cells this field is weak or absent, and a thicker absorber moves more of the generation away from Au and toward the junction. The useful thickness is set by a trade-off: more material absorbs more light, but carriers generated far from the junction are more likely to be lost before they are collected [79]. The highest PCE of every cell lies at 2.0 μm, the upper limit of the range, so no maximum was reached. We keep 0.8 μm as the baseline thickness for the following sections. At this thickness the −4 % cell has 96 % of its 2.0 μm efficiency with 40 % of the material, and the other cells 86 to 88 %.

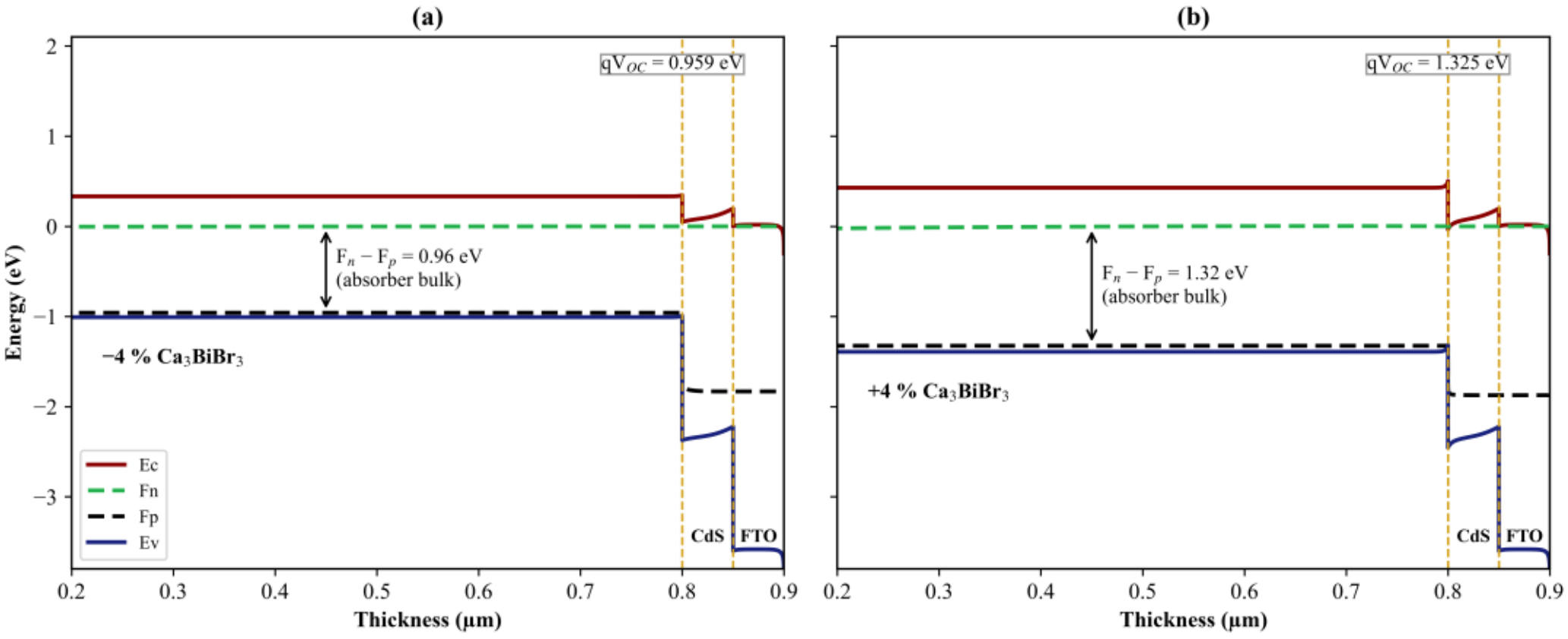

**Fig. 10.** Energy-band diagrams at open circuit for (a) −4 % and (b) +4 % strain. The arrow marks the quasi-Fermi level splitting in the absorber bulk, and the box gives $qV_{OC}$. The first 0.2 μm of the absorber next to Au is not shown.

Table 8 lists the photovoltaic parameters of the five cells at 0.8 μm. The unstrained cell has a PCE of 20.32 %, with $V_{OC}$ = 1.181 V, $J_{SC}$ = 19.69 mA $cm^{-2}$ and FF = 87.39 %. Compression raises the PCE to 22.50 % at −2 % and 27.37 % at −4 %, and tension lowers it to 18.47 % at +2 % and 16.98 % at +4 %. $J_{SC}$ and $V_{OC}$ change in opposite directions. From +4 to −4 % $J_{SC}$ increases by a factor of 2.2, from 15.05 to 32.61 mA $cm^{-2}$, while $V_{OC}$ falls by 28 %, from 1.325 to 0.959 V. Because the gain in current outweighs the loss in voltage, the narrowest gap gives the highest PCE. The Al/FTO/CdS/$Ca_3BiBr_3$/Au cell with

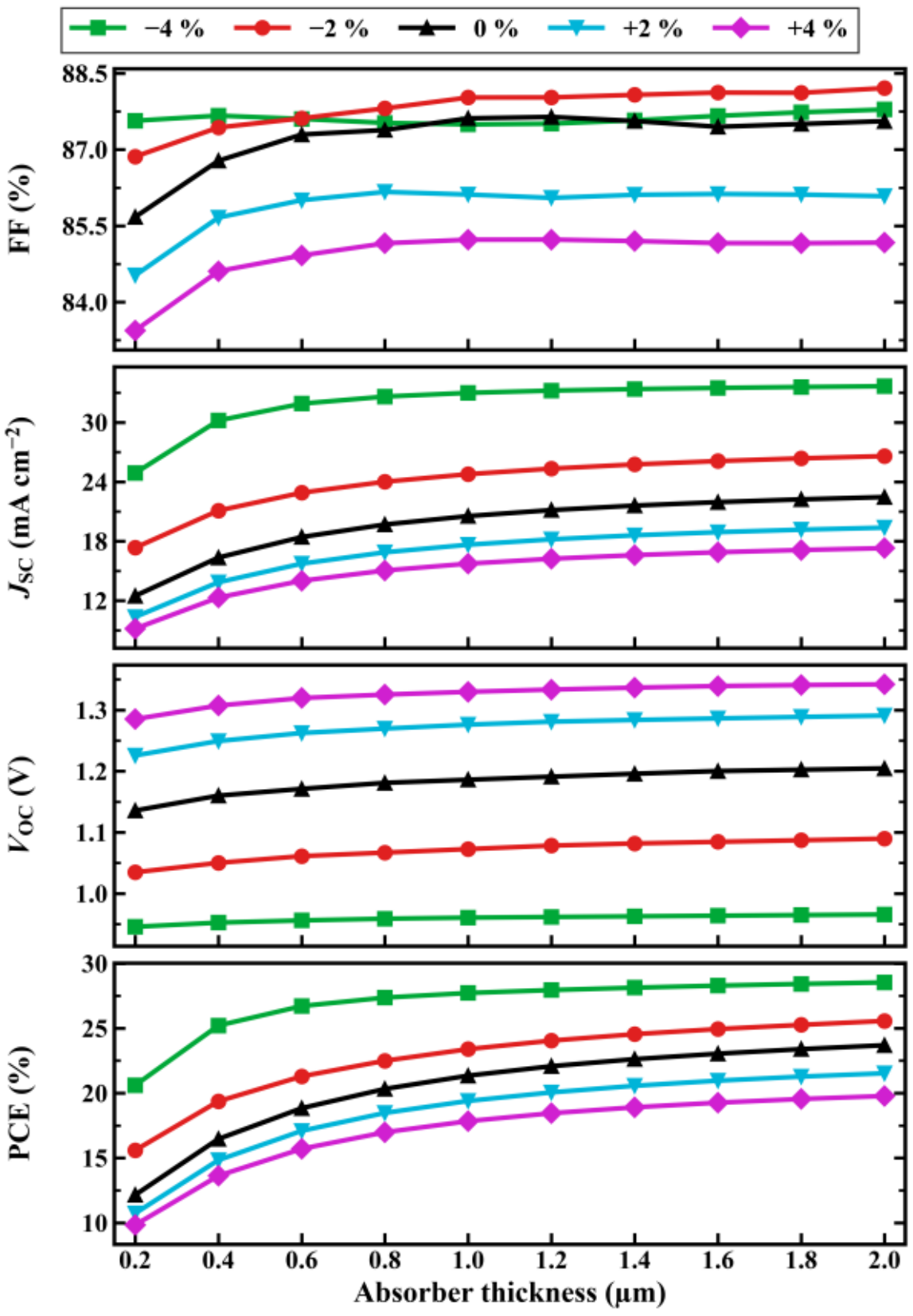

**Fig. 11.** Effect of the absorber thickness on FF, $J_{SC}$, $V_{OC}$ and PCE (top to bottom) at each strain.

**Table 8.** Photovoltaic parameters of the Al/FTO/CdS/$Ca_3BiBr_3$/Au cell at each strain (0.8 μm absorber, 300 K, AM1.5G).

| Strain (%) | $E_g$ (eV) | $V_{OC}$ (V) | $J_{SC}$ (mA $cm^{-2}$) | FF (%) | PCE (%) |
|---|---|---|---|---|---|
| −4 | 1.34 | 0.959 | 32.61 | 87.53 | 27.37 |
| −2 | 1.50 | 1.067 | 24.01 | 87.81 | 22.50 |
| 0 | 1.630 | 1.181 | 19.69 | 87.39 | 20.32 |
| +2 | 1.74 | 1.270 | 16.88 | 86.17 | 18.47 |
| +4 | 1.82 | 1.325 | 15.05 | 85.16 | 16.98 |

−4 % strain therefore has the highest simulated efficiency of the five baseline cells, and the next sections examine it in more detail. Its PCE of 27.37 % belongs to this baseline. Changing one parameter at a time gives higher values, such as 28.53 % at 2.0 μm (Section 3.6) and 28.86 % for a back-contact work function of 5.5 eV (Section 3.12).

### 3.7. Influence of the absorber acceptor and defect densities

Fig. 12 maps the −4 % cell over the acceptor density $N_A$ ($10^{14}$ to $10^{20}$ $cm^{-3}$) and the bulk defect density $N_t$ ($10^{10}$ to $10^{16}$ $cm^{-3}$) of the absorber. Defects have little effect up to $N_t = 10^{13}$ $cm^{-3}$, where the PCE stays within 0.4 percentage points of its value at $10^{10}$ $cm^{-3}$ for every $N_A$. At higher defect densities the loss depends strongly on doping. For $N_A = 10^{14}$ $cm^{-3}$, raising $N_t$ from $10^{13}$ to $10^{16}$ $cm^{-3}$ lowers the PCE from 27.99 to 20.96 % and $V_{OC}$ from 0.950 to 0.767 V, whereas for $N_A = 10^{18}$ $cm^{-3}$ the same increase lowers the PCE only from 27.37 to 26.17 % and $V_{OC}$ from 0.959 to 0.942 V. $J_{SC}$ changes by less than 1 mA $cm^{-2}$ with $N_t$ at any doping. More defect states raise the recombination rate in the absorber and so lower the efficiency of the cell [80]. Heavier doping reduces the density of electrons in the p-type bulk, and because recombination through midgap defects is limited by these minority carriers, it protects $V_{OC}$.

Doping has a cost in current. At $N_t = 10^{13}$ $cm^{-3}$, $J_{SC}$ falls from 33.92 mA $cm^{-2}$ for $N_A$ up to $10^{16}$ $cm^{-3}$ to 32.61 mA $cm^{-2}$ at $10^{18}$ $cm^{-3}$ and 28.04 mA $cm^{-2}$ at $10^{20}$ $cm^{-3}$. In a lightly doped absorber the field extends through the whole 0.8 μm layer and drives electrons to the junction, whereas heavy doping confines it to the two ends of the layer and weakens the band bending at Au, from 0.18 eV at $N_A = 10^{18}$ $cm^{-3}$ to 0.06 eV at $10^{20}$ $cm^{-3}$. $V_{OC}$ still rises with doping, to 0.984 V at $10^{19}$ $cm^{-3}$ and 1.036 V at $10^{20}$ $cm^{-3}$, but the PCE drops to 25.47 and 25.74 %. The best doping therefore depends on the defect density.

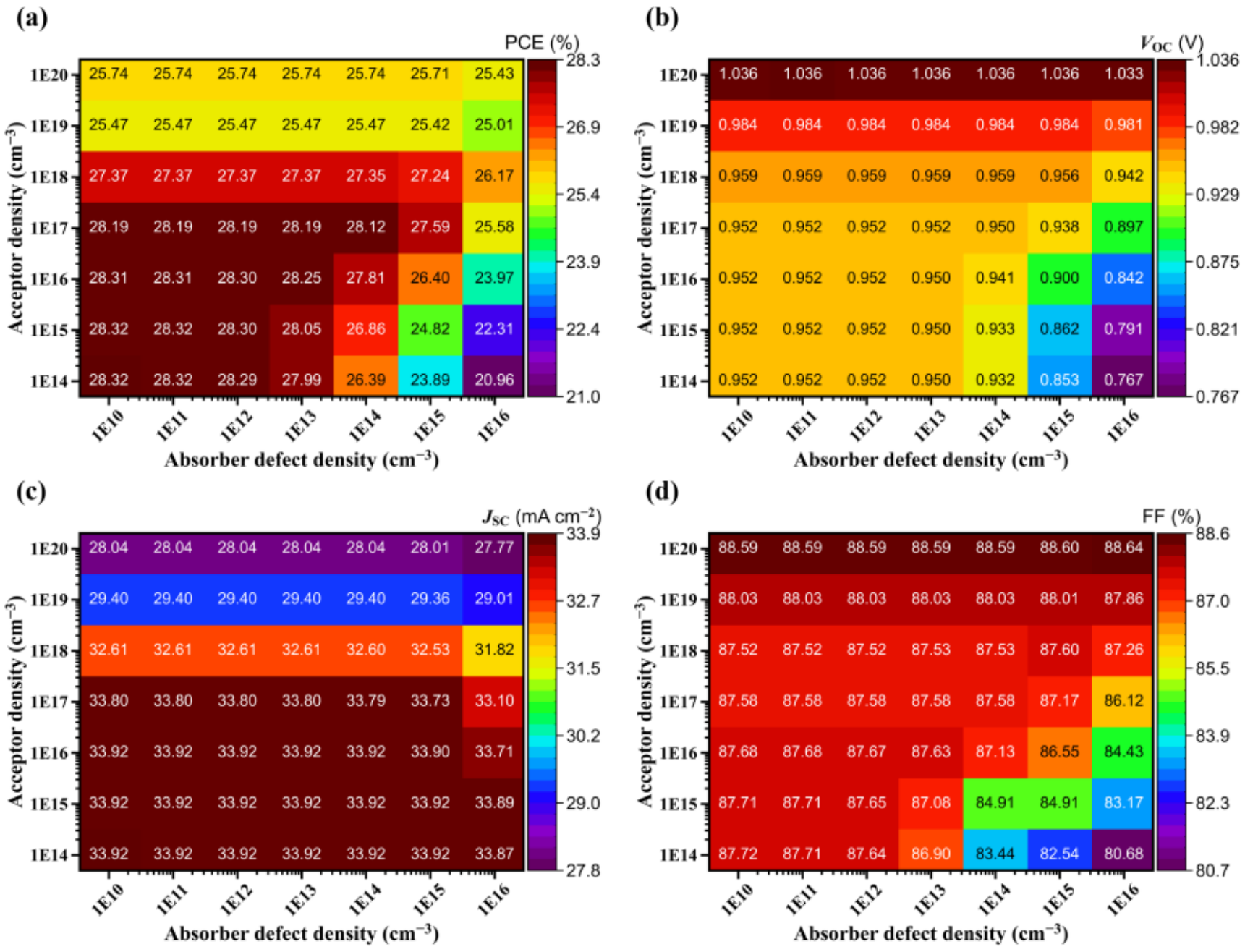

**Fig. 12.** Effect of the absorber defect density $N_t$ and acceptor density $N_A$ on (a) PCE, (b) $V_{OC}$, (c) $J_{SC}$ and (d) FF of the −4 % cell.

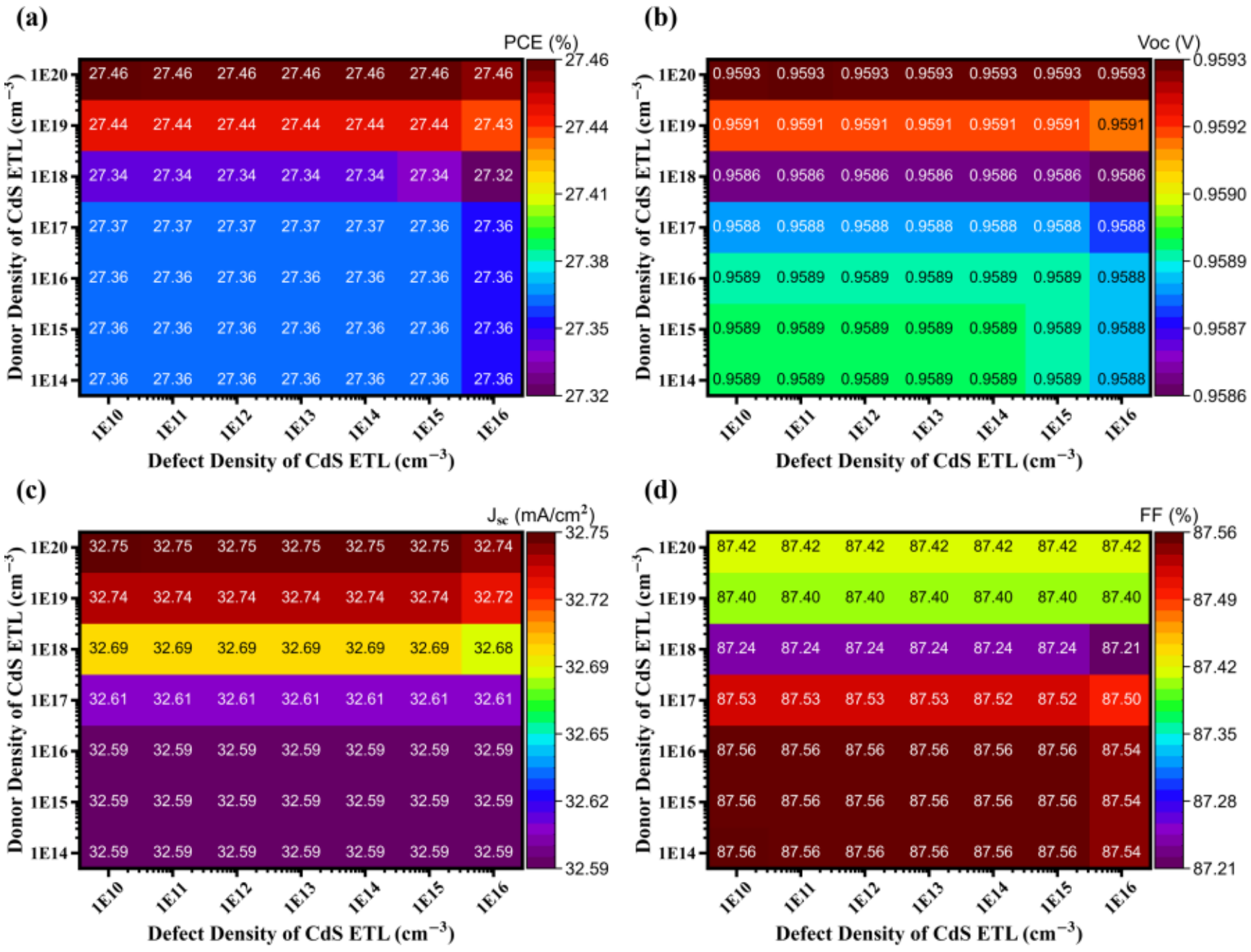

**Fig. 13.** Effect of the CdS donor density $N_D$ and defect density $N_t$ on (a) PCE, (b) $V_{OC}$, (c) $J_{SC}$ and (d) FF of the −4 % cell.

For $N_t \leq 10^{12}$ cm$^{-3}$ all doping levels up to $10^{16}$ cm$^{-3}$ give the same PCE within 0.02 points. The highest PCE is found at $10^{16}$ cm$^{-3}$ for $N_t = 10^{13}$ cm$^{-3}$, at $10^{17}$ cm$^{-3}$ for $N_t = 10^{14}$ and $10^{15}$ cm$^{-3}$, and at $10^{18}$ cm$^{-3}$ for $N_t = 10^{16}$ cm$^{-3}$. $N_A = 10^{17}$ cm$^{-3}$ is a good compromise, with a PCE of at least 28.1 % up to $N_t = 10^{14}$ cm$^{-3}$ and 25.58 % at $10^{16}$ cm$^{-3}$. Our baseline of $10^{18}$ cm$^{-3}$ gives 0.8 points less at $N_t = 10^{13}$ cm$^{-3}$ but makes the cell less sensitive to defects. The rows at $N_A = 10^{19}$ and $10^{20}$ cm$^{-3}$ need caution. This doping exceeds $N_V$ of the −4 % absorber ($6.52 \times 10^{18}$ cm$^{-3}$), so the material would be degenerate, non-degenerate carrier statistics no longer apply, and effects such as band-gap narrowing and Auger recombination, which are not among the inputs of Section 3.5, would become relevant.

### 3.8. Influence of the CdS donor and defect densities

Fig. 13 shows the −4 % cell for CdS donor densities $N_D$ between $10^{14}$ and $10^{20}$ cm$^{-3}$ and CdS defect densities between $10^{10}$ and $10^{16}$ cm$^{-3}$. The cell barely responds. Over the whole map the PCE stays between 27.32 and 27.46 %, $V_{OC}$ between 0.9586 and 0.9593 V, $J_{SC}$ between 32.59 and 32.75 mA cm$^{-2}$ and FF between 87.21 and 87.56 %. Defect states in a transport layer reduce the efficiency only if carriers recombine through them [80], and the CdS defects find few holes. The valence band offset of 1.38 eV keeps the holes of the absorber out of CdS, and holes generated by light inside the 50 nm layer are swept into the absorber. The doping and thickness of an electron transport layer mainly act on the internal field and the series resistance of a cell [81]. Here the donor density decides where the junction field lies: at $N_D = 10^{17}$ cm$^{-3}$ the bands drop by 0.61 eV across CdS and 0.14 eV in the absorber, and at $10^{18}$ cm$^{-3}$ the order is reversed, with 0.25 eV in CdS and 0.58 eV in the absorber, while $V_{OC}$ changes by only 0.2 mV. Donor densities of $10^{19}$ and $10^{20}$ cm$^{-3}$ exceed $N_C$ of CdS ($2.2 \times 10^{18}$ cm$^{-3}$), so these two rows also lie in the degenerate range and are indicative only.

### 3.9. Influence of the interface defect density

Fig. 14 combines the defect density $N_{it}$ of the $Ca_3BiBr_3$/CdS interface, from $10^{10}$ to $10^{16}$ cm$^{-2}$, with the absorber thickness, from 0.3 to 2.1 μm, for the −4 % cell. The two variables act almost independently. Thickness controls $J_{SC}$, which rises from 28.35 mA cm$^{-2}$ at 0.3 μm to 33.69 mA cm$^{-2}$ at 2.1 μm and changes by less than 0.03 mA cm$^{-2}$ with $N_{it}$. The interface controls $V_{OC}$ and FF. At 0.9 μm $V_{OC}$ falls from 0.960 V at $N_{it} = 10^{10}$ cm$^{-2}$ to 0.861 V at $10^{13}$ cm$^{-2}$ and 0.654 V at $10^{16}$ cm$^{-2}$, FF falls from 87.48 to 82.13 %, and the PCE from 27.57 to 24.00 and 17.62 %. Above $10^{13}$ $cm^{-2}$ $V_{OC}$ drops by about 70 mV per decade of $N_{it}$, and a thicker absorber does not make up for the loss: at $10^{16}$ $cm^{-2}$ $V_{OC}$ is 0.649 V at 0.3 μm and 0.655 V at 2.1 μm. Keeping the PCE loss below 0.4 percentage points at every thickness requires $N_{it} \leq 10^{11}$ $cm^{-2}$, and at $10^{12}$ $cm^{-2}$ the loss is already 1.3 to 1.8 points. Our baseline, $N_{it} = 10^{10}$ $cm^{-2}$ with a 0.8 μm absorber, lies in the region where the interface costs almost nothing.

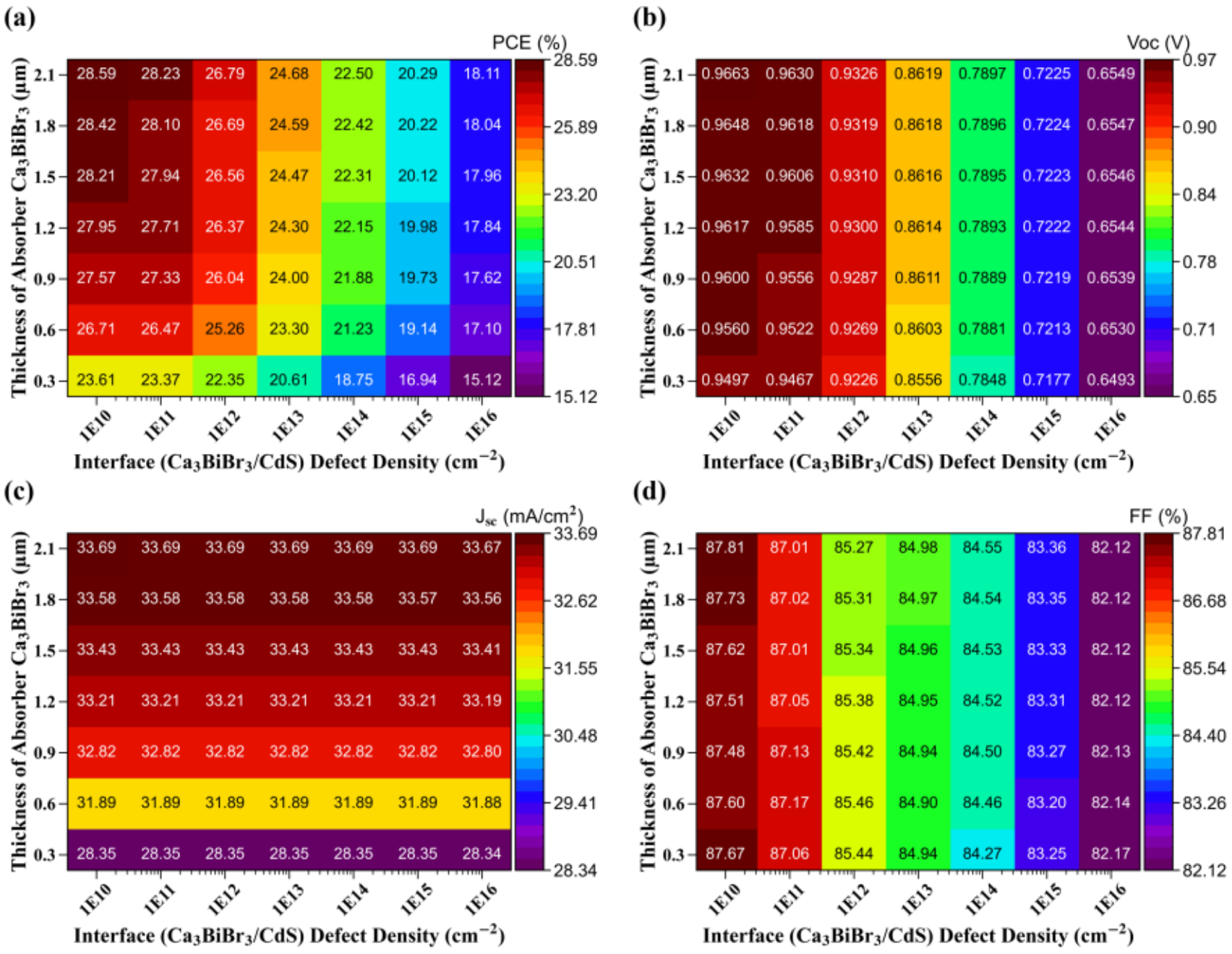

**Fig. 14.** Effect of the absorber thickness and the $Ca_3BiBr_3$/CdS interface defect density $N_{it}$ on (a) PCE, (b) $V_{OC}$, (c) $J_{SC}$ and (d) FF of the −4 % cell.

### 3.10. Influence of the operating temperature

Solar cells normally run above room temperature, so we varied the temperature from 280 to 480 K. Fig. 15 shows the −4 % cell, and Table 9 compares the five strains. For the −4 % cell, as in earlier simulations [82], $V_{OC}$, FF and PCE fall as the temperature rises. The PCE of the −4 % cell drops from 28.82 % at 280 K to 27.37 % at 300 K and 15.40 % at 480 K. $V_{OC}$ decreases almost linearly from 0.993 to 0.631 V and FF from 88.55 to 76.80 %, while $J_{SC}$ decreases by only 1.0 mA $cm^{-2}$. At a higher temperature the carrier densities that belong to a given splitting of the quasi-Fermi levels grow exponentially, so recombination balances the photocurrent at a lower voltage. The slope $dV_{OC}/dT$ lies between −1.77 and −1.85 mV $K^{-1}$ at all strains. Relative to its value at 300 K, the PCE decreases by 0.25 % per K at −4 %, 0.18 % per K at 0 % and 0.14 % per K at +4 %, because a similar voltage loss is a larger fraction of a smaller $V_{OC}$. The −4 % cell remains the best at every temperature, but its lead over the +4 % cell shrinks from 10.4 percentage points at 300 K to 3.0 points at 480 K. Poor heat dissipation would push the cell temperature higher still, and the operating temperature has to be considered when such absorbers are built into modules.

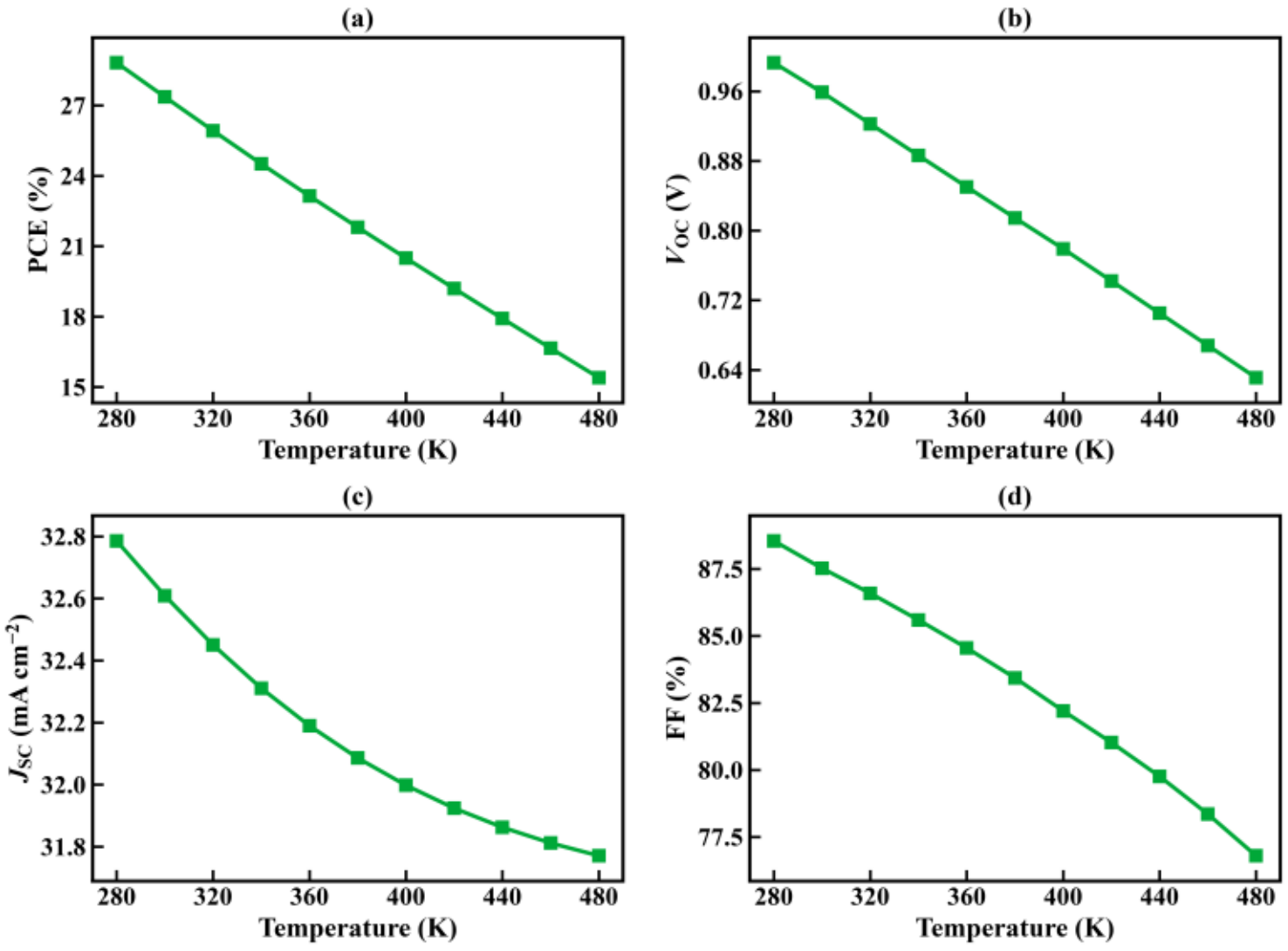

**Fig. 15.** Effect of the operating temperature on (a) PCE, (b) $V_{OC}$, (c) $J_{SC}$ and (d) FF of the −4 % cell.

**Table 9.** PCE and $V_{OC}$ of the $Ca_3BiBr_3$ cell at selected temperatures for each strain. The slope $dV_{OC}/dT$ is a linear fit between 280 and 480 K.

| Strain (%) | PCE, 280 K (%) | PCE, 300 K (%) | PCE, 380 K (%) | PCE, 480 K (%) | $V_{OC}$, 280 K (V) | $V_{OC}$, 480 K (V) | $dV_{OC}/dT$ (mV $K^{-1}$) |
| --- | --- | --- | --- | --- | --- | --- | --- |
| −4 | 28.82 | 27.37 | 21.81 | 15.40 | 0.993 | 0.631 | −1.81 |
| −2 | 23.34 | 22.50 | 18.88 | 14.17 | 1.102 | 0.738 | −1.82 |
| 0 | 20.81 | 20.32 | 17.51 | 13.55 | 1.212 | 0.844 | −1.85 |
| +2 | 18.72 | 18.47 | 16.44 | 12.97 | 1.295 | 0.934 | −1.84 |
| +4 | 17.15 | 16.98 | 15.50 | 12.42 | 1.341 | 0.999 | −1.77 |

### 3.11. Influence of series and shunt resistance

Series resistance collects the resistances of the layers, the metal contacts and the external leads, while shunt resistance stands for leakage paths across the junction. Both reduce the output of a cell [83], which is why a small $R_s$ and a large $R_{sh}$ are sought [84]. Fig. 16 shows the −4 % cell for $R_s$ between 0 and 6 $\Omega$ $cm^2$ and $R_{sh}$ between 10 and $10^7$ $\Omega$ $cm^2$, both applied as external resistances. $R_s$ acts mainly on FF. At $R_{sh} = 10^7$ $\Omega$ $cm^2$, raising $R_s$ from 0 to 6 $\Omega$ $cm^2$ lowers FF from 87.52 to 68.81 % and the PCE from 27.36 to 21.50 %, about 1 percentage point per $\Omega$ $cm^2$, while $V_{OC}$ and $J_{SC}$ stay the same. $R_{sh}$ has little effect down to $10^4$ $\Omega$ $cm^2$, where the PCE is still 27.29 %. It falls to 26.62 % at $10^3$ $\Omega$ $cm^2$ and 20.00 % at $10^2$ $\Omega$ $cm^2$. At 10 $\Omega$ $cm^2$ the shunt carries most of the photocurrent, the J–V curve becomes a straight line with FF = 25 %, and $V_{OC}$ drops to 0.326 V. $V_{OC}$ thus reacts to $R_{sh}$ rather than to $R_s$, and $J_{SC}$ decreases only when a low $R_{sh}$ is combined with a finite $R_s$, to 20.38 mA cm$^{-2}$ for 10 and 6 $\Omega$ cm$^2$. For the −4 % cell, $R_s \leq 1$ $\Omega$ cm$^2$ and $R_{sh} \geq 10^3$ $\Omega$ cm$^2$ each keep the loss to about 1 point or less.

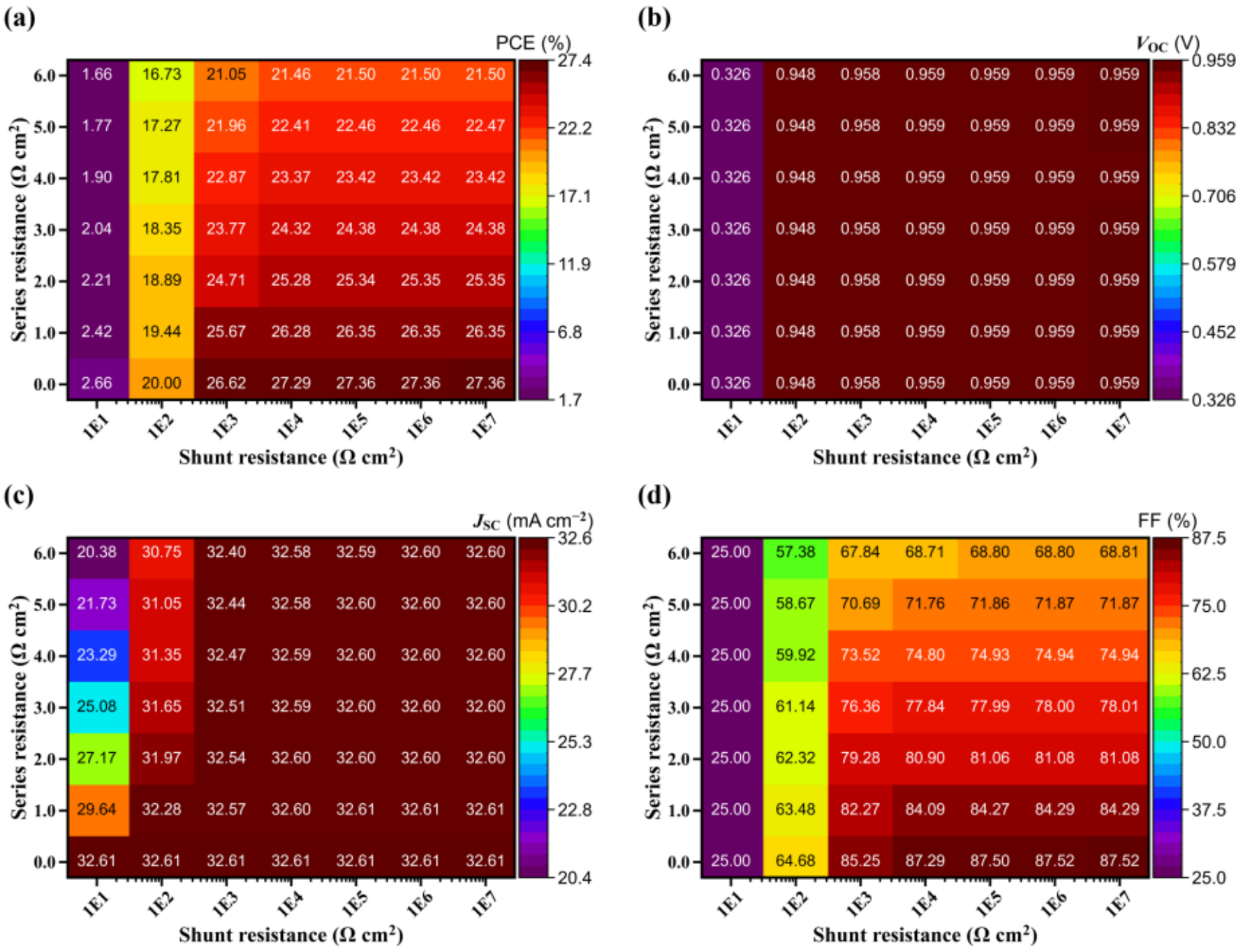

**Fig. 16.** Effect of the series resistance $R_s$ and shunt resistance $R_{sh}$ on (a) PCE, (b) $V_{OC}$, (c) $J_{SC}$ and (d) FF of the −4 % cell.

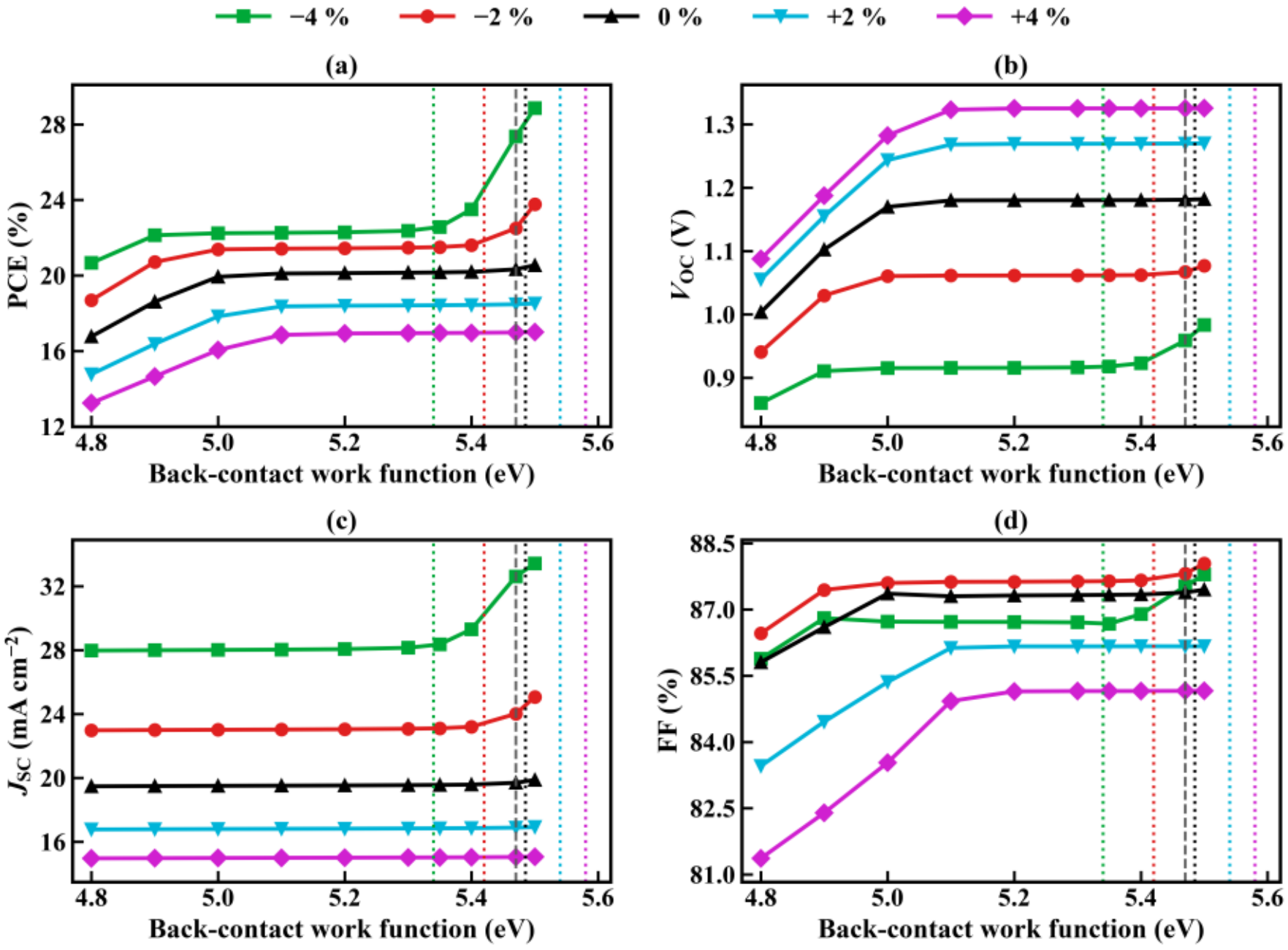

**Fig. 17.** Effect of the back-contact work function on (a) PCE, (b) $V_{OC}$, (c) $J_{SC}$ and (d) FF at each strain. The dashed line marks Au (5.47 eV), and the dotted lines mark $|E_V|$ of each absorber.

### 3.12. Influence of the back-contact work function

The metal used at the back of a perovskite cell affects both the band alignment and the recombination at the contact [85]. Since the Au contact sets the back-surface field of the compressed cells (Section 3.5), we varied the work function $W$ of the back contact from 4.8 to 5.5 eV at every strain (Fig. 17). Between 5.0 and 5.3 eV the PCE of the −4 % cell stays near 22.3 %. It rises once $W$ exceeds $|E_V|$ of the absorber, 5.34 eV, reaching 22.57 % at 5.35 eV, 27.37 % with Au (5.47 eV) and 28.86 % at 5.5 eV. From 5.35 to 5.47 eV $J_{SC}$ increases from 28.36 to 32.61 mA cm$^{-2}$ and $V_{OC}$ from 0.918 to 0.959 V. A work function above $|E_V|$ bends the bands upwards at the contact, and this field keeps electrons away from the metal. The lead of the −4 % cell over the −2 % cell depends on this field: it is less than 1 percentage point between 5.0 and 5.3 eV and 4.9 points with Au.

The tensile cells gain almost nothing from a higher $W$ in this range, because their $E_V$ lies deeper than 5.5 eV. At +4 % the PCE is 16.85 % at 5.1 eV and 17.00 % at 5.5 eV, and below about 5.1 eV it decreases, to 13.24 % at 4.8 eV, where a hole barrier at the contact lowers $V_{OC}$ from 1.325 to 1.088 V. The order of the five strains is the same at every work function. The PCE of the −4 % cell exceeds that of the +4 % cell by 5.4 percentage points at 5.1 eV and by 10.4 points with Au, and raising $W$ from 5.1 to 5.47 eV therefore widens the difference between the two cells by 5.0 points. A back contact with a work function above $|E_V|$ of the absorber, or a hole transport layer that blocks electrons, would be needed to keep this benefit. The threshold follows from the estimated $E_V$ and should be checked once the band edges of $Ca_3BiBr_3$ have been measured.

### 3.13. J–V and QE characteristics

On an illuminated current density–voltage (J–V) curve, $J_{SC}$ is read at zero bias and $V_{OC}$ where the current changes sign [86]. The quantum efficiency (QE) counts the collected carriers per incident photon at each wavelength [87], so its spectrum shows where the cell uses the light well and where photons are lost to recombination, reflection or transmission [88]. Figs. 18 and 19 give the J–V and QE curves of the five cells. The parameters read from the J–V curves are those of Table 8, and each curve reaches zero at the $V_{OC}$ listed there. FF stays between 87.4 and 87.8 % under compression and without strain and falls to 85.16 % at +4 %.

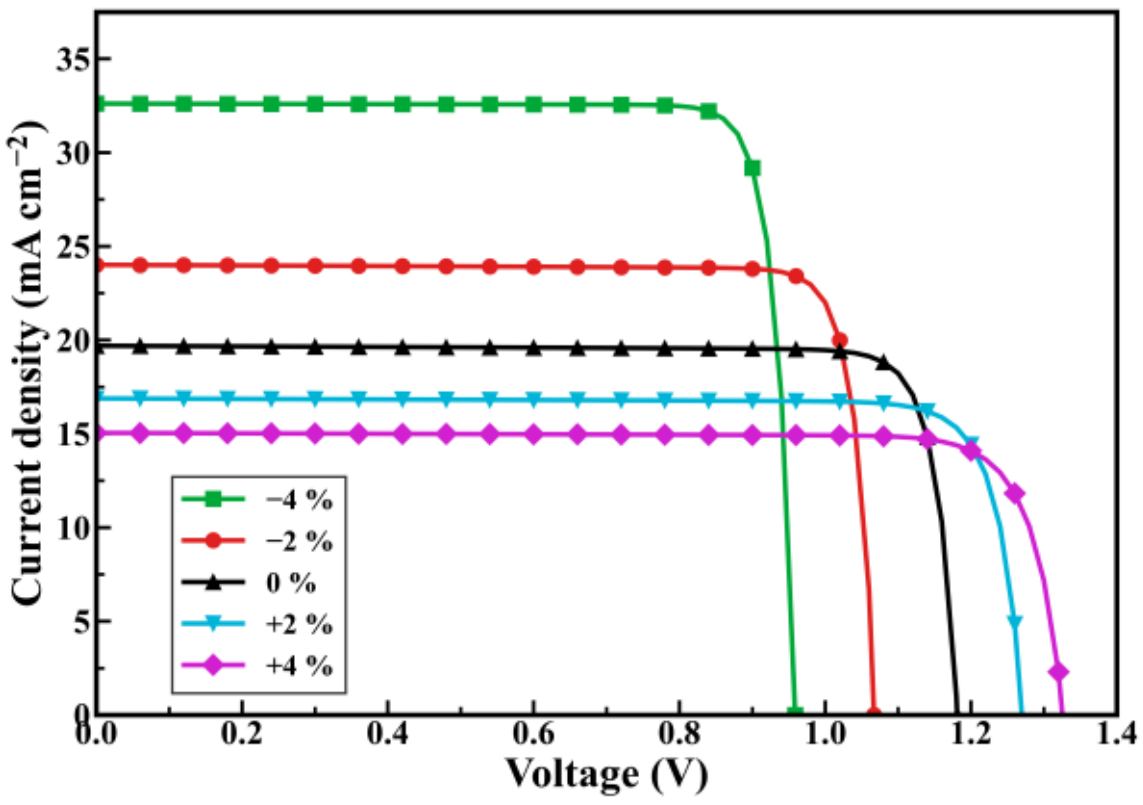

**Fig. 18.** Current density–voltage characteristics of the Al/FTO/CdS/$Ca_3BiBr_3$/Au cell at each strain (0.8 µm absorber, 300 K, AM1.5G).

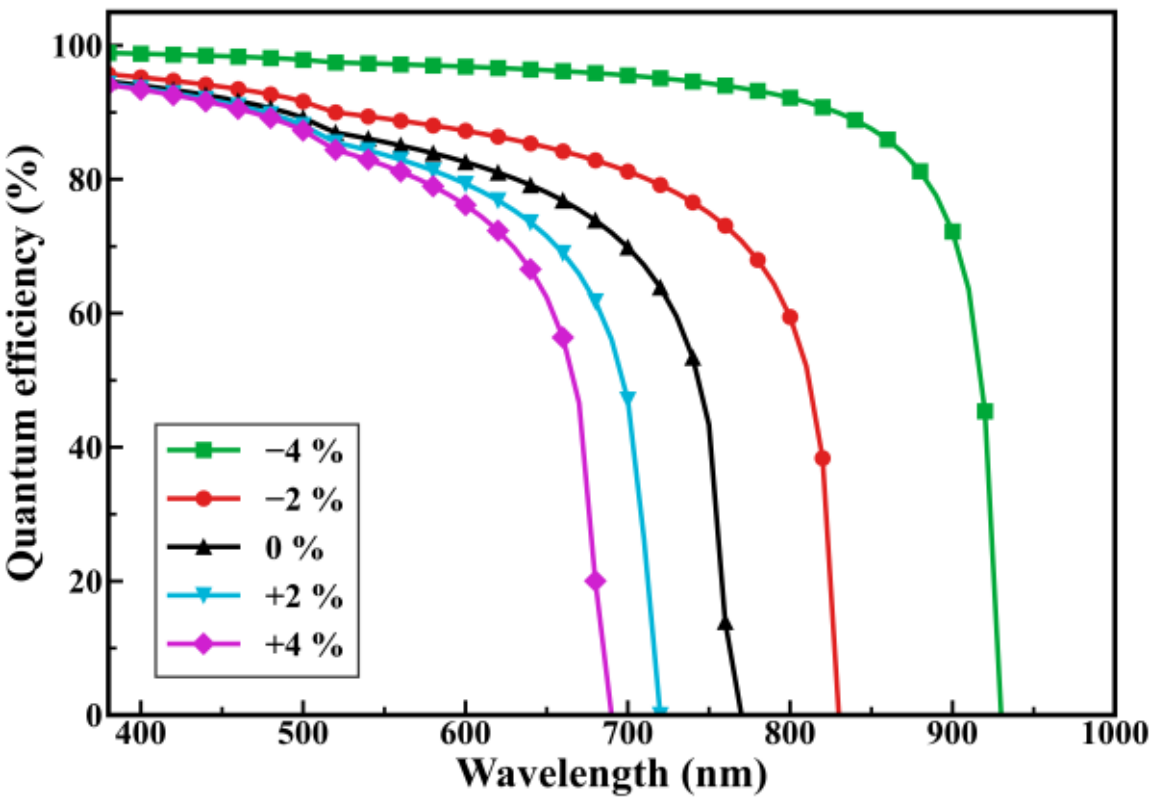

**Fig. 19.** Quantum efficiency of the cell at 0 V as a function of wavelength at each strain.

Each QE curve in Fig. 19 falls to zero near the band gap of its absorber, so the response of the cell reaches further into the near infrared as compression narrows the gap. In the −4 % cell the QE decreases slowly, from 98.8 % at 400 nm to 92.2 % at 800 nm, whereas in the other cells it drops earlier; at 600 nm it is 96.8 % at −4 %, 82.6 % at 0 % and 76.2 % at +4 %. Near the gap the absorption is weak, so long-wavelength light generates electrons deep in the absorber, close to Au. The slower decrease in the −4 % cell is consistent with its back-surface field, which returns electrons to the junction; at 0 % this field is weak and under tension it is absent (Section 3.5). Integrated over the AM1.5G spectrum, the QE reproduces the $J_{SC}$ values of Table 8 within 0.04 mA $cm^{-2}$. This agreement shows that the two sets of simulated curves are consistent with each other.

## 3.14. Comparison with prior studies

$Ca_3BiBr_3$ contains no lead, and at −4 % strain the simulated baseline cell reaches a PCE of 27.37 %. Lead-based perovskites such as $CH_3NH_3PbI_3$ remain the reference for efficiency, but their lead content raises environmental concerns [44], and their volatile organic cation makes them sensitive to heat, light and moisture, so they need careful encapsulation [2]. $Ca_3BiBr_3$ has no organic component, and its lattice is dynamically and mechanically stable over the whole strain range (Sections 3.1 and 3.4), although a finished device would still be encapsulated. Only the absorber is free of lead, however. The cell also contains a CdS layer, and cadmium is toxic, so the complete device cannot be called environmentally harmless. Strain has been shown to improve the photovoltaic performance of several materials [89].

Table 10 compares our cells with published simulations. The entries differ in absorber gap, transport layers, contacts and assumed defect densities, so the comparison is indicative. The −4 % cell exceeds most of them. Only the $Sr_3SbI_3$ cell of Reza et al. (28.05 %) [90] and the $Ca_3BiBr_3$ cell of Biswas et al. (28.57 %), which has a CBTS hole transport layer [40], reach a higher PCE. The unstrained cell, at 20.32 %, lies close to the FTO/CdS/$Sr_3PBr_3$/Au and FTO/CdS/$Ca_3AsI_3$/Au cells of Islam et al. [91], which have our layer sequence without the Al front contact.

The −4 % cell is a theoretical configuration. A linear strain of −4 % along all three axes reduces the unit-cell volume by 11.53 % (Table 1), and a device would have to hold this compression evenly through an absorber that is 800 nm thick. The known ways of straining a film act differently. A stressed underlayer or a lattice-mismatched substrate imposes strain in the plane of the film during growth [23], while the lattice parameter normal to the film is free to relax. Bending or stretching a flexible substrate also strains the film along in-plane directions and does not reproduce homogeneous isotropic compression. A mismatch of several per cent is difficult to keep in a film of this thickness, because the film can relax by forming dislocations or cracks, and the defects left at the interface would add to $N_{it}$, which lowers $V_{OC}$ (Section 3.9). Some strain appears whether it is wanted or not. $Ca_3BiBr_3$ and the layers around it will expand differently with temperature, so cooling after deposition leaves the film strained, and the temperature cycles of operation keep changing that strain and, with it, the gap. In-plane strain lowers the cubic symmetry and may move the band edges by other amounts than those in Table 2. Calculations for biaxial strain and measurements on grown films are needed to find out how much of the predicted trend survives in a real cell.

**Table 10.** Simulated photovoltaic parameters of the $Ca_3BiBr_3$ cells compared with published SCAPS-1D results for other perovskite absorbers.

| Device structure | $V_{OC}$ (V) | $J_{SC}$ (mA cm$^{-2}$) | FF (%) | PCE (%) | Ref. |
| --- | --- | --- | --- | --- | --- |
| FTO/$SnS_2$/$Ca_3PBr_3$/Ni | 1.25 | 12.43 | 87.18 | 13.66 | [92] |
| $C_{60}$/$CsGeI_3$/CuSCN | 1.017 | 19.65 | 88.13 | 17.61 | [93] |
| FTO/$SnS_2$/$Sr_3NCl_3$/Au | 1.24 | 16.79 | 86.44 | 18.11 | [94] |
| FTO/CdS/$Ca_3AsI_3$/Au | 1.04 | 22.35 | 84.97 | 19.75 | [91] |
| FTO/CdS/$Sr_3PBr_3$/Au | 1.05 | 22.92 | 86.06 | 20.71 | [91] |
| FTO/$SnS_2$/$Sr_3AsBr_3$/Ni | 1.04 | 23.04 | 86.27 | 20.83 | [92] |
| FTO/$SnS_2$/$Ca_3SbI_3$ | 1.11 | 21.87 | 85.85 | 20.87 | [95] |
| FTO/ZnO/$KSnI_3$/CuI/Au | 1.443 | 17.06 | 85.24 | 20.99 | [96] |
| FTO/$SnS_2$/$Ca_3PI_3$/Ni | 1.13 | 23.32 | 85.08 | 22.47 | [92] |
| $SnO_2$/$CH_3NH_3SnI_3$/CuSCN | 0.921 | 34.38 | 74.46 | 23.57 | [97] |
| FTO/$WS_2$/$RbPbBr_3$/Au | 0.897 | 34.55 | 79.23 | 24.56 | [98] |
| FTO/$Zn(O_{0.3},S_{0.7})$/$FASnI_3$/CuSCN/Au | 1.086 | 28.12 | 84.96 | 25.94 | [99] |
| FTO/$SnS_2$/$Sr_3PI_3$/Ni | 0.900 | 36.11 | 84.06 | 27.32 | [92] |
| Al/FTO/$SnS_2$/$Sr_3SbI_3$/Ni | 0.93 | 34.67 | 87.31 | 28.05 | [90] |
| Ag/FTO/ZnO/$Ca_3BiBr_3$/CBTS/Ni | 1.154 | 27.96 | 88.52 | 28.57 | [40] |
| Al/FTO/CdS/$Ca_3BiBr_3$/Au (0 %) | 1.181 | 19.69 | 87.39 | 20.32 | This work |
| Al/FTO/CdS/$Ca_3BiBr_3$/Au (−4 %) | 0.959 | 32.61 | 87.53 | 27.37 | This work |

### 3.15. Limitations and future perspectives

In the device simulations the electron affinity comes from a fixed electronegativity, so the band offsets, the contact barriers and the back-surface field are estimates. The analytical absorption law takes only the gap from DFT, and the permittivity contains only the electronic part. The mobilities, defect densities, capture cross sections and surface recombination velocities are assumed and do not change with strain. The baseline has no resistive losses, and its efficiencies compare five strains within one architecture.

No $Ca_3BiBr_3$ cell has been measured against these simulations. Slab calculations would place the band edges relative to vacuum, and a study of biaxial strain would come closer to a real film. The calculated absorption spectra could then replace the analytical law in the device simulations. On the experimental side, the growth of $Ca_3BiBr_3$ films and measurements of their gap, mobility and defect density would supply the inputs that are now assumed.

## 4. Conclusion

Strain from −4 to +4 % was applied to the lead-free halide perovskite $Ca_3BiBr_3$, and its structural, electronic, optical and mechanical response, together with the performance of solar cells that use it as absorber, was studied with DFT and SCAPS-1D. With the PBE functional the gap is direct at $\Gamma$ and equals 1.82, 1.74, 1.630, 1.50 and 1.34 eV at +4, +2, 0, −2 and −4 % strain, and the crystal remains a semiconductor throughout. The unstrained lattice has no imaginary phonon modes, the Born criteria hold at every strain, and compression to −4 % makes the crystal ductile. $Ca_3BiBr_3$ absorbs visible light strongly, with $\alpha$ between $1.3 \times 10^5$ and $2.6 \times 10^5$ cm$^{-1}$ from 400 to 550 nm. In the simulated Al/FTO/CdS/$Ca_3BiBr_3$/Au cell, −4 % strain gives the best output, with $V_{OC}$ = 0.959 V, $J_{SC}$ = 32.61 mA cm$^{-2}$, FF = 87.53 % and PCE = 27.37 %, and +4 % strain the weakest, with 1.325 V, 15.05 mA cm$^{-2}$, 85.16 % and 16.98 %. These results support further work on compressed $Ca_3BiBr_3$ as a lead-free absorber for photovoltaic and optoelectronic devices.

## CRediT authorship contribution statement

**Parmith Utsho:** Conceptualization, Methodology, Software, Formal analysis, Investigation, Data curation, Validation, Visualization, Writing – original draft, Writing – review & editing. **Manik Ibrahim:** Conceptualization, Methodology, Software, Formal analysis, Investigation, Data curation, Validation, Visualization, Writing – original draft, Writing – review & editing. **Purbita Mahalder:** Conceptualization, Methodology, Software, Formal analysis, Investigation, Data curation, Validation, Visualization, Writing – original draft, Writing – review & editing. All authors contributed equally to this work.

## Declaration of competing interest

The authors declare that they have no known competing financial interests or personal relationships that could have appeared to influence the work reported in this paper.

## Data availability

Data will be made available on request.

## Acknowledgements

The authors thank Dr. Rafiqul Islam and Md Sakib Hasan Khan for providing computational resources.